\RequirePackage[table]{xcolor}
\documentclass[journal,twoside,web]{ieeecolor}
\usepackage{array}
\usepackage{tmi2}
\usepackage{cite}
\usepackage{framed,multirow}
\usepackage{comment}
\usepackage{booktabs}  % \toprule, \midrule, \bottomrule, \cmidrule, \addlinespace
\usepackage{colortbl}  % \rowcolor
\usepackage{amsmath,amssymb,amsfonts,mathbbol}
\usepackage{latexsym}
\usepackage{soul}
\usepackage{algorithmic}
\usepackage{graphicx}
\usepackage{textcomp}

\usepackage{adjustbox}
\usepackage{float}
\usepackage{url}
\usepackage[table]{xcolor}
\usepackage{pifont}

\usepackage{stfloats}
\usepackage{longtable}
\usepackage[linesnumbered,ruled,vlined]{algorithm2e}
\usepackage[font=small,justification=justified,belowskip=2pt,aboveskip=2pt]{caption}

\renewcommand{\arraystretch}{1.4}
\usepackage{hyperref}
\hypersetup{
    colorlinks=true,
    linkcolor=blue,
    filecolor=magenta,
    urlcolor=cyan,
    pdftitle={LEAF-MRI},
}

\SetKwInput{KwInput}{Input}                % Set the Input
\SetKwInput{KwOutput}{Output}              % set the Output

\floatname{algorithm}{Algorithm}

\def\SP#1{\textsuperscript{#1}}

\definecolor{newcolor}{rgb}{.8,.349,.1}
\definecolor{brightcerulean}{rgb}{0.11, 0.62, 0.74}
\newcommand*{\note}[1]{}

\usepackage{fontawesome5}
\usepackage{makecell}
\definecolor{trainc}{HTML}{D9480F}
\definecolor{frozc}{HTML}{4C8EDA}
\newcommand{\tr}{\textcolor{trainc}{\faFire}}
\newcommand{\fz}{\textcolor{frozc}{\faSnowflake[regular]}}
\newcommand{\na}{\textcolor{black!25}{--}}

\newcommand{\pp}[2]{\makebox[2.9em][r]{#1}\,\makebox[2.5em][l]{\scriptsize\textcolor{black!45}{(#2\%)}}}
\newcommand{\pd}[2]{\makebox[2.9em][r]{\textbf{#1}}\,\makebox[2.5em][l]{\scriptsize\textcolor{trainc}{(#2\%)}}}
\newcommand{\bb}[2]{\makecell[c]{#1\\[-2pt]{\scriptsize\textcolor{black!45}{#2}}}}
\begin{document}

\title{Local Equilibrium Adaptation of \\Foundation Models for MRI Reconstruction}
\author{Valiyeh A. Nezhad, and Tolga \c{C}ukur \vspace{-1.5cm}
\\
\thanks{\\
This study was supported in part by a TUBA GEBIP 2015 and a BAGEP 2017 fellowship, and by the EuroHPC Joint Undertaking via access to Arrhenius at NAISS, Sweden (Corresponding author: Tolga Çukur).}
\thanks{V.A. Nezhad, and T. Çukur are with the Department of Electrical and Electronics Engineering, and the National Magnetic Resonance Research Center, Bilkent University, Ankara, Turkey (e-mail: \{valiyeh.ansarian@, cukur@ee.\}bilkent.edu.tr).}
}

\maketitle

\begin{abstract}
Medical foundation models (FMs) offer access to rich visual representations learned from multimodal datasets substantially larger than raw k-space datasets typically available to build MRI reconstruction models. However, their use in MRI has primarily focused on downstream image analysis, whereas recent attempts to incorporate their pretrained representations into image formation through feature-based regularization or unrolling have yielded limited gains over task-specific reconstruction methods. Here we propose LEAF-MRI, a physics-aware adaptation framework that reconciles pretrained priors with subject-specific measurements by establishing local equilibria at successive decoder stages of a frozen FM. Each local equilibrium adapter guides iterative refinement of a separate image-domain reconstruction state under a fixed decoder representation, restricting learned corrections to the nullspace of a stage-specific imaging operator. As the reconstruction state propagates across adapters at finer resolutions, adapter-matched data consistency incorporates progressively larger regions of acquired k-space. By decoupling iterative image refinement from the propagation of pretrained representations, LEAF-MRI computes multiple local equilibria with a single forward pass through the FM. Our theoretical analysis characterizes the uniqueness and convergence of local equilibria and explains how iterative refinement within each adapter reduces sensitivity to initialization, limiting the propagation of reconstruction errors across adapters. With less than 1\% of the FM parameter count trainable, LEAF-MRI attains similar performance across FM backbones, and outperforms data-driven adaptation and unrolled integration of the same backbones as well as state-of-the-art task-specific and FM-based reconstruction methods in nearly all within- and cross-dataset evaluations on brain and knee MRI.
\end{abstract}

\begin{IEEEkeywords}
MRI reconstruction, foundation models, equilibrium, data consistency, adaptation.
\vspace{-0.3cm}
\end{IEEEkeywords}

\bstctlcite{IEEEexample:BSTcontrol}

\section{Introduction}

Magnetic resonance imaging (MRI) is an indispensable diagnostic tool due to its flexible soft-tissue contrast, yet its relatively long acquisition times often impede clinical workflow. A common strategy for accelerating MRI scans is to reconstruct images from undersampled k-space acquisitions by solving a challenging inverse problem \cite{lustig2007sparse}. Deep learning (DL) methods have substantially improved reconstruction quality over the past decade by learning image priors from training data \cite{Wang2016,Hammernik2017}. These priors have been incorporated into direct methods \cite{zhu2018image} and physics-driven methods that explicitly account for the MRI imaging operator through data-consistency (DC) operations \cite{Schlemper2017,MoDl,Variational_end2end}, with transformer and generative models further expanding the capacity to learn image priors \cite{korkmaz2022unsupervised,fdb,chung2022score,mirza2026flex}. Despite these advances, accurate recovery of anatomical detail from undersampled acquisitions in DL methods depends on the scale and diversity of the training data \cite{mrireview}. This dependence is particularly restrictive in MRI as publicly accessible raw k-space datasets remain relatively limited in both number and scale \cite{zbontar2018fastmri}. Transfer learning across anatomies and imaging domains has been previously explored to alleviate this problem, but the relatively compact dataset sizes limit the diversity of image structures that can be learned and transferred to the target reconstruction task \cite{dar2020transfer,knoll2019transfer,pmlr-v172-lin22a}.

Recent advances in large-scale visual pretraining for building foundation models (FMs) offer a potential remedy to this limitation by enabling the learning of more general image priors from substantially larger image collections \cite{oquab2023dinov2}. Several FMs have recently been developed to address MRI reconstruction, either by accommodating diverse acquisition protocols within cardiac MRI \cite{zhang2025foundation,lyu2026crunet,wang2026sdum} or by treating MRI reconstruction alongside image restoration tasks for other modalities and natural images (e.g., denoising, deblurring, inpainting) within a single backbone \cite{RAM}. The former have limited anatomical coverage, restricting the generality of the learned image priors beyond cardiac applications. The latter prioritizes generality across substantially different image distributions and inverse problems over specialization to MRI reconstruction. Meanwhile, most FMs in medical imaging have been developed for analysis of already reconstructed images \cite{niu2026foundation,radioDINO,triad,biomedclip,medsiglip}, for which substantially larger and more anatomically diverse training collections are available than for raw k-space data. These analysis-oriented models offer a rich source of anatomical priors, but are pretrained without explicit consideration of the MRI imaging operator that is essential to the reconstruction task, lacking a mechanism for enforcing consistency with acquired data.

Given the growing availability of analysis-oriented FMs, a particularly promising alternative for MRI reconstruction is to adapt their pretrained representations specifically for image formation under acquisition constraints. A few recent studies have begun to explore this direction by using pretrained representations to supervise a separate reconstruction network \cite{feng2026foundation} or by incorporating FMs as feature extractors into unrolled reconstruction networks \cite{hashmi2026foundation,lyu2026fmrecon}, requiring repeated FM evaluations as the reconstruction evolves. While these studies have demonstrated the feasibility of exploiting pretrained representations for MRI reconstruction with potential benefits under domain shifts, current FM-based methods have generally attained performance comparable to that of conventional task-specific reconstruction methods in in-domain settings \cite{hashmi2026foundation,lyu2026fmrecon}. These findings suggest that the potential of FMs for improving MRI reconstruction has not yet been fully realized.

We hypothesize that the relatively modest gains reported in the literature might arise in part from how pretrained representations are used for image formation. When pretrained representations guide the optimization of a compact reconstruction network \cite{feng2026foundation}, their contribution to image formation is only indirect. Unrolled FM integration \cite{hashmi2026foundation,lyu2026fmrecon} makes more direct use of pretrained representations by conditioning learned corrections interleaved with DC, following the general structure of unrolled reconstruction networks \cite{Hammernik2017,ilicak2026dune}. However, representations learned for image analysis can encode anatomical structure without necessarily distinguishing subject-specific detail from plausible anatomy. A single feature-conditioned correction combined with DC at each cascade may thus be insufficient to reconcile pretrained anatomical priors with subject-specific measurements. This difficulty may be further compounded as the representation is reextracted from each intermediate reconstruction, so that no correction is carried to convergence under a given conditioning.

\begin{figure*}[t]
\vspace{-0.15cm}
\begin{minipage}[t]{0.24\textwidth}\vspace{0pt}\captionsetup{justification=justified,singlelinecheck=false}
\caption{\textbf{Overview of LEAF-MRI.} \textbf{(a)} Local equilibrium adapters attached to a frozen foundation model read representations $\mathbf{f}_j$ at $J$ decoder stages induced by the zero-filled reconstruction of undersampled data. The reconstruction state is refined across adapters, with adapter-matched DC incorporating progressively larger regions of acquired k-space at finer decoder resolutions. The final adapter returns $\widehat{\mathbf{x}}$. \textbf{(b)} Within adapter $j$, the correction head $\mathcal{G}_{\phi}$ predicts image updates from the current reconstruction state $\mathbf{x}_j^t$ and its measurement residual, conditioned on $\mathbf{h}_j$ derived from the decoder representation and incoming reconstruction state. The range--null update $\Phi_j$ preserves the measurement-determined component while iteratively refining image content left unresolved by undersampling until equilibrium.}
\label{fig:overview}
\end{minipage}\hfill
\begin{minipage}[t]{0.74\textwidth}\vspace{0pt}\centering
\includegraphics[width=\linewidth]{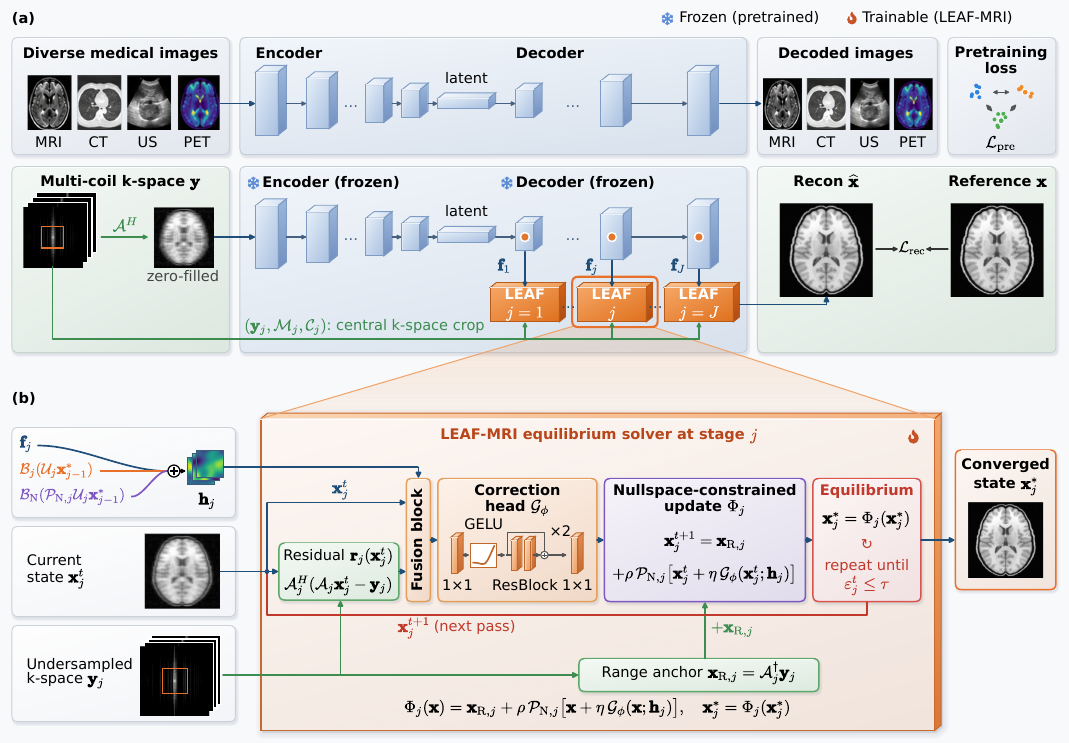}
\end{minipage}
\end{figure*}

In this study, we propose \emph{LEAF-MRI}, a physics-aware local equilibrium technique for parameter-efficient adaptation of foundation models to MRI reconstruction (Fig. \ref{fig:overview}). LEAF-MRI keeps the underlying FM backbone frozen and attaches trainable local equilibrium adapters at selected decoder stages. Within each adapter, a shared correction head uses the corresponding decoder representation and incoming reconstruction state to guide iterative refinement toward equilibrium, with learned corrections restricted to the nullspace of the stage-specific imaging operator so that pretrained priors act only on image content left undetermined by the acquired data (Fig. \ref{fig:geometry}). As the reconstruction state propagates across adapters at progressively finer resolutions, adapter-matched DC incorporates larger regions of acquired k-space. Since iterative refinement is confined to the adapters, only a single forward pass through the FM is required. Through theoretical analyses, we establish conditions for uniqueness and convergence of the local equilibria and characterize how refinement toward equilibrium mitigates the influence of initialization and governs error propagation across adapters. With a trainable parameter count below 1\% of that of the FM backbone, LEAF-MRI outperforms alternative adaptation strategies as well as task-specific and FM-based reconstruction methods on brain and knee MRI. Code is available at {\small{\url{https://github.com/icon-lab/LEAF-MRI}}}.

\vspace{0.1cm}
\subsubsection*{\textbf{Contributions}}
\begin{itemize}
\item We introduce a novel physics-aware local equilibrium technique for adapting frozen foundation models to MRI reconstruction, through iterative range--null refinement under fixed decoder representations and adapter-matched DC across successive decoder resolutions.
\item We establish uniqueness and convergence conditions for the local equilibria, derive a variational characterization under energy-gradient corrections, and bound refinement errors within and across adapters.
\item We demonstrate parameter-efficient adaptation of three FMs to brain and knee MRI, outperforming alternative adaptation strategies and state-of-the-art reconstruction methods in-domain and across datasets with less than 1\% of the FM parameter count trainable.
\end{itemize}

\section{Related Work}

\textbf{Foundation Models in MRI Reconstruction.}
Current reconstruction-oriented FMs relevant to MRI have largely been developed either to handle diverse scan protocols within a single anatomy, namely cardiac MRI \cite{zhang2025foundation,lyu2026crunet,wang2026sdum}, or to handle various inverse problems across diverse modalities \cite{RAM}. The former have limited anatomical coverage and the latter prioritize generality over specialization to MRI reconstruction, with both requiring large collections of training data that is non-trivial to curate for all MRI applications. In contrast, analysis-oriented FMs can be pretrained on substantially larger medical image collections \cite{radioDINO,triad,biomedclip,medsiglip} without access to the underlying k-space acquisitions. Hence, they may serve as a more accessible route to integrating FMs into MRI reconstruction.

A few recent studies have explored this direction. Feng et al. \cite{feng2026foundation} have incorporated pretrained representations into the training objective of a task-specific reconstruction network. Hashmi et al. \cite{hashmi2026foundation} have incorporated a frozen visual encoder into each cascade of an unrolled network, reevaluating the encoder as the reconstruction changes across cascades. Lyu et al. \cite{lyu2026fmrecon} have employed modulation of pretrained representations and reconstruction features across cascades. In these unrolled integrations, pretrained representations guide image refinement, while the resulting reconstructions in turn influence the conditioning at subsequent cascades. The conditioning thus shifts from one cascade to the next, and refinement is never reconciled with a given representation. LEAF-MRI instead decouples the propagation of pretrained representations from physics-constrained image refinement. At each adaptation point, a fixed decoder representation guides refinement toward equilibrium, allowing recovery of missing anatomical detail without altering the pretrained mapping.

\textbf{Conventional Adaptation of Foundation Models.}
Two widely used strategies to adapt pretrained FMs to downstream tasks in the DL literature are full fine-tuning and parameter-efficient approaches such as low-rank adaptation \cite{hu2022lora,acelora}. In principle, these strategies can be applied to adapt an analysis-oriented FM to MRI reconstruction using images derived from undersampled and fully-sampled data as model inputs and outputs. However, as both rely on supervision from the training pairs alone, the adapted FM remains purely data-driven without an explicit mechanism to enforce consistency with the acquired data of new test subjects, potentially compromising reconstruction fidelity \cite{MoDl}. LEAF-MRI instead couples FM adaptation to the MRI imaging operator by using pretrained representations to guide equilibrium refinement of a separate image-domain reconstruction state at multiple resolutions. This enables the use of pretrained anatomical priors to recover image content left undetermined by acquired k-space data without disrupting the pretrained representations.

\textbf{Relation to Task-Specific Reconstruction Methods.}
In MRI reconstruction, equilibrium modeling has primarily been used to increase the effective number of cascades in unrolled networks without incurring heavy memory requirements \cite{gilton2021deep,cui2023equilibrated}, whereas nullspace learning has been used to recover missing image content while preserving measurement-determined information \cite{wen2023conditional,alatan2026guidance}. Importantly, both mechanisms have generally been investigated in compact task-specific networks where image priors are learned directly from comparatively small training datasets with raw k-space data.

In LEAF-MRI, the two mechanisms are instead brought together to address a distinct problem: reconciling image priors already encoded at multiple resolutions of a pretrained FM with subject-specific measurements. Accordingly, the role of each mechanism differs from that in task-specific reconstruction. First, conventional equilibrium methods incorporate a learned regularization module into a fixed-point map, with a single equilibrium computed to obtain the final reconstruction \cite{gilton2021deep}. Individual equilibria in LEAF-MRI are instead associated with decoder representations at different resolutions, and each equilibrium provides an intermediate reconstruction state that conditions subsequent equilibria. Second, in conventional nullspace learning, learned corrections are typically restricted to the nullspace of a fixed imaging operator at the final reconstruction resolution. In LEAF-MRI, the imaging operator is instead matched to the resolution of each local equilibrium, with the measurement-determined and nullspace components reestablished at individual adaptation points. This enables recovery of anatomical detail from pretrained representations under progressively finer measurement constraints.

\section{Theory}

\subsection{Problem Formulation}
Let $\mathbf{x}$ denote the MR image obtained from fully-sampled data and $\mathbf{y}$ the undersampled acquisition, related by $\mathbf{y}=\mathcal{A}\mathbf{x}$, where $\mathcal{A}=\mathcal{M}\mathcal{F}\mathcal{C}$ is the imaging operator with coil sensitivities $\mathcal{C}$, Fourier transform $\mathcal{F}$, and sampling mask $\mathcal{M}$. MRI reconstruction seeks an estimate $\widehat{\mathbf{x}}$ of $\mathbf{x}$ from $\mathbf{y}$. We consider a pretrained FM with $L_e$ encoder ($\mathcal{E}$) and $L_d$ decoder ($\mathcal{D}$) stages parameterized by $\theta$, which remain frozen. Supplying the zero-filled reconstruction $\mathbf{h}_{0}^{e}=\mathcal{A}^{H}\mathbf{y}$ to the first encoder stage and propagating it through the FM gives:
\begin{equation}
\mathbf{h}_{\ell}^{e}=\mathcal{E}_{\theta_{\ell}^{e}}(\mathbf{h}_{\ell-1}^{e});\quad
\mathbf{h}_{0}^{d}=\mathbf{h}_{L_e}^{e};\quad
\mathbf{h}_{\ell}^{d}=\mathcal{D}_{\theta_{\ell}^{d}}(\mathbf{h}_{\ell-1}^{d}),
\label{eq:foundation_mapping}
\end{equation}
with a zero-shot reconstruction estimate $\widehat{\mathbf{x}}=\mathbf{h}_{L_d}^{d}$. Although $\mathcal{A}^{H}\mathbf{y}$ carries information on $\mathbf{y}$, the pretrained mapping contains no mechanism that constrains its representations or its output to satisfy those measurements. Here, our objective is to adapt this frozen FM to MRI reconstruction with lightweight trainable parameters $\phi$, $|\phi|\ll|\theta|$. The adapted model $\mathcal{R}_{\theta,\phi}$ should map $\mathbf{y}$ to $\widehat{\mathbf{x}}$, while $\phi$ is learned from training pairs $\{(\mathbf{y}_i,\mathbf{x}_i)\}_{i=1}^{N}$ reserved for model adaptation:
\begin{equation}
\min_{\phi}\frac{1}{N}\sum_{i=1}^{N}\|\mathcal{R}_{\theta,\phi}(\mathbf{y}_i)-\mathbf{x}_i\|_{2}^{2},\qquad \theta\ \mathrm{fixed}.
\label{eq:adaptation_objective}
\end{equation}

\subsection{LEAF-MRI}
LEAF-MRI leaves the propagation in Eq.~\ref{eq:foundation_mapping} unchanged and attaches $J$ local equilibrium adapters to a sparse set of decoder stages $\mathcal{S}=\{\ell_1,\ldots,\ell_J\}$, $J\ll L_d$, ordered by increasing spatial resolution (Fig.~\ref{fig:overview}). To allow pretrained representations to guide successive image corrections without repeated evaluation of the FM, adapter $j$ iteratively refines a separate reconstruction state toward equilibrium $\mathbf{x}_j^{*}$ under a fixed decoder representation $\mathbf{f}_j:=\mathbf{h}_{\ell_j}^{d}$. The equilibrium state is propagated to the subsequent adapter, with the final adapter returning $\widehat{\mathbf{x}}=\mathbf{x}_J^{*}$ at the acquisition resolution.

\subsubsection{\underline{Local Equilibrium Adapters}} \textbf{Architecture.} A given adapter $j$ in LEAF-MRI receives the decoder representation at that stage $\mathbf{f}_j$ and the reconstruction state $\mathbf{x}_{j-1}^{*}$ recovered at the preceding adaptation point (Fig.~\ref{fig:overview}b). To accommodate the increase in spatial resolution across adaptation points, $\mathbf{x}_{j-1}^{*}$ is upsampled to the current grid by $\mathcal{U}_j$. For $j=1$, the zero-filled reconstruction serves as the incoming state $\mathbf{x}_0^*=\mathcal{A}_1^H\mathbf{y}_1$ (with $\mathcal{U}_1=\mathbf{I}$). The adapter then establishes an equilibrium in a separate image-domain reconstruction state conditioned jointly on these two inputs. 

To allow anatomical information recovered at earlier stages to guide subsequent recovery of missing image content, the conditioning is formed by fusing the decoder representation, the incoming reconstruction state and its nullspace component under the \textit{stage-specific imaging operator} $\mathcal{A}_j$ (Eq.~\ref{eq:adapter_matched_operator}):
\begin{equation}
\mathbf{h}_j=\mathbf{f}_j+\mathcal{B}_j(\mathcal{U}_j\mathbf{x}_{j-1}^{*})+\mathcal{B}_{\mathrm{N}}(\mathcal{P}_{\mathrm{N},j}\mathcal{U}_j\mathbf{x}_{j-1}^{*}),
\label{eq:conditioning}
\end{equation}
where $\mathcal{P}_{\mathrm{N},j}$ denotes the nullspace projector associated with $\mathcal{A}_j$ (Eq.~\ref{eq:adapter_range_null}), and $\mathcal{B}_j$ and $\mathcal{B}_{\mathrm{N}}$ embed the incoming state and its nullspace component into the feature space of $\mathbf{f}_j$, respectively.

To incorporate the measurements associated with $\mathcal{A}_j$ while retaining information recovered at earlier stages, \textit{adapter-matched DC} is applied to the incoming reconstruction state to obtain the initialization for the current state:
\begin{align}
\mathbf{x}_j^0 &= \mathcal{U}_j\mathbf{x}_{j-1}^{*}+\mathcal{A}_j^{\dagger}(\mathbf{y}_j-\mathcal{A}_j\mathcal{U}_j\mathbf{x}_{j-1}^{*})\nonumber\\
&=\mathbf{x}_{\mathrm{R},j}+\mathcal{P}_{\mathrm{N},j}\mathcal{U}_j\mathbf{x}_{j-1}^{*}.
\label{eq:adapter_initial_state}
\end{align}
Here, $\mathbf{y}_j$ are the measurements incorporated at adaptation point $j$, $\dagger$ denotes the pseudoinverse, and $\mathbf{x}_{\mathrm{R},j}$ denotes the measurement-determined component, both specified below.

Starting from $\mathbf{x}_j^0$, a convolutional correction head $\mathcal{G}_{\phi}$ receives the current reconstruction state $\mathbf{x}_j^t$, the fixed conditioning $\mathbf{h}_j$ and the measurement residual $\mathbf{r}_j(\mathbf{x}_j^{t})=\mathcal{A}_j^{H}(\mathcal{A}_j\mathbf{x}_j^{t}-\mathbf{y}_j)$. Since the residual is a function of the state, it is included in the dependence of $\mathcal{G}_{\phi}$ on $\mathbf{x}_j^t$. To recover missing anatomical detail with the aid of pretrained representations while preserving the measurement-determined component, LEAF-MRI restricts iterative refinement to the nullspace of $\mathcal{A}_j$:
\begin{equation}
\mathbf{x}_{j}^{t+1}=\Phi_j(\mathbf{x}_{j}^{t}):=\mathbf{x}_{\mathrm{R},j}+\rho\,\mathcal{P}_{\mathrm{N},j}\!\left[\mathbf{x}_{j}^{t}+\eta\,\mathcal{G}_{\phi}(\mathbf{x}_{j}^{t};\mathbf{h}_j)\right],
\label{eq:local_equilibrium_update}
\end{equation}
where $\eta>0$ is the step size and $\rho\in(0,1)$ is a damping factor. The reconstruction state is thus the equilibrium variable, whereas the conditioning remains fixed throughout refinement. Upon convergence, adapter $j$ returns $\mathbf{x}_j^{*}=\Phi_j(\mathbf{x}_j^{*})$, which serves both to initialize and to condition the subsequent stage. Trainable parameters $\phi$ comprise those of the correction head and embedding convolutions, with the correction head and $\mathcal{B}_{\mathrm{N}}$ shared across adapters to limit their total number.

\begin{figure}[t]
\centering\includegraphics[width=0.95\columnwidth]{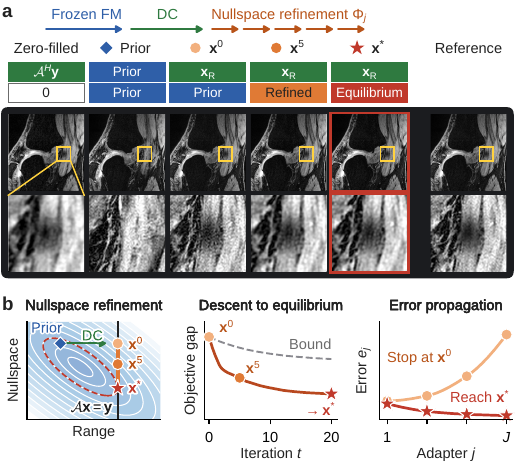}
\caption{\textbf{Conceptual illustration of LEAF-MRI.} \textbf{(a)} Given the zero-filled input, the frozen FM produces a prior image that can miss subject-specific anatomy. Applying DC, shown here directly on the prior image for simplicity, yields $\mathbf{x}^0$, whose range component is set by the measurements ($\mathbf{x}_\mathrm{R}$, top boxes) while its nullspace component still comes from the prior (bottom boxes). Successive iterations of $\Phi_j$ preserve the range component and refine the nullspace component until equilibrium $\mathbf{x}^*$ is reached. Magnified regions are shown in the bottom row. \textbf{(b)} Left: iterative refinement along the measurement-consistent set $\mathcal{A}\mathbf{x}=\mathbf{y}$ toward the constrained minimizer $\mathbf{x}^*$. Middle: reduction in the normalized objective gap over iterations, with its theoretical bound (dashed); the vertical axis does not start at zero. Right: errors $e_j$ accumulate across adapters without local refinement, whereas equilibrium refinement keeps them controlled.}
\label{fig:geometry}
\end{figure}

\textbf{Stage-specific imaging operator.} To constrain refinement with progressively finer measurement information, LEAF-MRI defines the imaging operator on the reconstruction grid at each adaptation point. Let $\mathcal{W}_j$ extract the centered $n_j^{x}\times n_j^{y}$ region of the full k-space grid, where $n_j^{x}\times n_j^{y}$ is the spatial grid of the reconstruction state at adaptation point $j$. Restricting the acquisition to this region gives:
\begin{equation}
\mathcal{A}_{j}=\mathcal{M}_{j}\mathcal{F}_{j}\mathcal{C}_{j},\quad \mathcal{M}_{j}=\mathcal{W}_{j}\mathcal{M}\mathcal{W}_{j}^{T},\quad \mathbf{y}_{j}=\mathcal{W}_{j}\mathbf{y},
\label{eq:adapter_matched_operator}
\end{equation}
where $\mathcal{F}_j$ is the Fourier transform on grid $j$, and $\mathcal{C}_j$ contains the coil sensitivities sampled on that grid. The measurement-determined component and the nullspace projector used in Eqs.~\ref{eq:conditioning}--\ref{eq:local_equilibrium_update} are then given by:
\begin{equation}
\mathbf{x}_{\mathrm{R},j}=\mathcal{A}_{j}^{\dagger}\mathbf{y}_{j},\qquad \mathcal{P}_{\mathrm{N},j}=\mathbf{I}-\mathcal{A}_{j}^{\dagger}\mathcal{A}_{j},
\label{eq:adapter_range_null}
\end{equation}
where $\mathcal{P}_{\mathrm{N},j}$ projects onto $\operatorname{null}(\mathcal{A}_j)$, the subspace of image variations that leave the stage-specific measurements unchanged \cite{schwab2019deep,benisrael2003generalized}. Since $\mathcal{A}_j\mathbf{x}_{\mathrm{R},j}=\mathcal{A}_j\mathcal{A}_j^{\dagger}\mathbf{y}_j$, equal to $\mathbf{y}_j$ for consistent stage-specific measurements, we define the measurement-consistent set $\mathcal{X}_j=\{\mathbf{v}:\mathcal{A}_j\mathbf{v}=\mathcal{A}_j\mathbf{x}_{\mathrm{R},j}\}$. Any $\mathbf{x}\in\mathcal{X}_j$ can be decomposed as $\mathbf{x}_{\mathrm{R},j}+\mathbf{n}$, where $\mathbf{n}=\mathcal{P}_{\mathrm{N},j}\mathbf{x}$. Applying $\mathcal{A}_j$ to Eq.~\ref{eq:local_equilibrium_update} and using $\mathcal{A}_j\mathcal{P}_{\mathrm{N},j}=\mathbf{0}$ then gives:
\begin{equation}
\mathcal{A}_j\mathbf{x}_j^{t+1}=\mathcal{A}_j\mathbf{x}_{\mathrm{R},j},\qquad \forall\,t\geq 0.
\label{eq:local_iterate_dc}
\end{equation}
Thus, every iterate remains on $\mathcal{X}_j$, and the correction acts only on content left undetermined by the measurements instead of being partly overwritten by a subsequent DC step.

\textbf{Adapter-matched DC.} To retain anatomical information recovered at preceding adaptation points to the extent permitted by the current measurement constraints, the initialization in Eq.~\ref{eq:adapter_initial_state} performs a minimum-change projection of the upsampled reconstruction state onto $\mathcal{X}_j$ \cite{benisrael2003generalized}:
\begin{equation}
\mathbf{x}_j^0=\arg\min_{\mathbf{v}\in\mathcal{X}_j}\|\mathbf{v}-\mathcal{U}_j\mathbf{x}_{j-1}^{*}\|_2^2.
\label{eq:adapter_projection}
\end{equation}
Since each central k-space region contains that of the preceding adaptation point, with $(\mathcal{A}_J,\mathbf{y}_J)=(\mathcal{A},\mathbf{y})$ at the final one, the measurement residual of the upsampled state vanishes in the previously constrained region for consistent stage-specific measurements and an upsampling that preserves the preceding central k-space. The correction applied by adapter-matched DC is then driven solely by the newly incorporated measurements, while its minimum-change property corrects discrepancies introduced by the grid transition and preserves the nullspace component of the upsampled reconstruction.

\subsubsection{\underline{Analysis of Local Equilibria}}
We next characterize what each equilibrium solves, whether refinement reaches it, and how errors propagate across adapters.

\textbf{Variational characterization.} Substituting the equilibrium condition $\mathbf{x}_j^{*}=\Phi_j(\mathbf{x}_j^{*})$ into Eq.~\ref{eq:local_equilibrium_update} gives:
\begin{equation}
\mathcal{P}_{\mathrm{N},j}\!\left[\lambda(\mathbf{x}_j^{*}-\mathbf{x}_{\mathrm{R},j})-\mathcal{G}_{\phi}(\mathbf{x}_j^{*};\mathbf{h}_j)\right]=\mathbf{0},
\label{eq:equilibrium_condition}
\end{equation}
where $\lambda=(1-\rho)/(\rho\eta)$. Thus, damping influences the equilibrium itself through the $\lambda$-weighted nullspace term. To examine this influence, we consider corrections admitting an energy-based representation $\mathcal{G}_{\phi}(\cdot\,;\mathbf{h}_j)=-\nabla E(\cdot\,;\mathbf{h}_j)$ for a differentiable energy $E$, and identify Eq.~\ref{eq:equilibrium_condition} as the first-order optimality condition for the following variational problem:
\begin{equation}
\min_{\mathbf{x}\in\mathcal{X}_j}\;F_j(\mathbf{x}),\qquad F_j(\mathbf{x})=E(\mathbf{x};\mathbf{h}_j)+\frac{\lambda}{2}\|\mathcal{P}_{\mathrm{N},j}\mathbf{x}\|_2^2.
\label{eq:variational_problem}
\end{equation}
This characterization clarifies how the equilibrium reconciles learned image priors with the measurements: the conditioning shapes the energy, damping regularizes the recovered nullspace component, and the measurements enter as hard constraints.

\textbf{Convergence.} Having characterized the solution sought by each adapter, we examine whether refinement under a fixed conditioning leads to the same equilibrium irrespective of initialization. Suppose $\mathcal{G}_{\phi}$ is $L_{\mathcal{G}}$-Lipschitz with respect to the state on $\mathcal{X}_j$. Using the nonexpansiveness of $\mathcal{P}_{\mathrm{N},j}$ \cite{schwab2019deep}, we observe the following relationship:
\begin{equation}
\|\Phi_j(\mathbf{u})-\Phi_j(\mathbf{v})\|_2\leq q_j\|\mathbf{u}-\mathbf{v}\|_2,\qquad q_j=\rho(1+\eta L_{\mathcal{G}}),
\label{eq:contraction_condition}
\end{equation}
for $\mathbf{u},\mathbf{v}\in\mathcal{X}_j$. Thus, for $L_{\mathcal{G}}<\lambda$, successive iterations contract the distance between reconstruction states ($q_j<1$). Applying Banach's fixed-point theorem, these states can be shown to converge to a unique equilibrium from any initialization:
\begin{equation}
\|\mathbf{x}_{j}^{t}-\mathbf{x}_{j}^{*}\|_{2}\leq q_j^{t}\|\mathbf{x}_{j}^{0}-\mathbf{x}_{j}^{*}\|_{2}.
\label{eq:equilibrium_convergence}
\end{equation}
The same condition also ensures that the equilibrium solves the aforementioned variational problem in the gradient-field case, since the operator $\lambda(\mathbf{x}-\mathbf{x}_{\mathrm{R},j})-\mathcal{G}_{\phi}(\mathbf{x};\mathbf{h}_j)$ is strongly monotone on $\mathcal{X}_j$ with constant at least $\lambda-L_{\mathcal{G}}$ \cite{bauschke2017convex}. Importantly, for fixed $\eta$, reducing $\rho$ broadens the conditions for convergence while strengthening nullspace regularization.

While Eq.~\ref{eq:equilibrium_convergence} characterizes the distance to equilibrium, the energy-based representation also allows us to quantify the progress of refinement in terms of the reconstruction objective. Substituting $\mathcal{G}_{\phi}=-\nabla E$ into Eq.~\ref{eq:local_equilibrium_update} for $\mathbf{x}\in\mathcal{X}_j$ yields:
\begin{equation}
\Phi_j(\mathbf{x})=\mathbf{x}-\rho\eta\mathcal{P}_{\mathrm{N},j}\nabla F_j(\mathbf{x}),
\label{eq:projected_gradient}
\end{equation}
showing that the proposed update reduces $F_j$ through a projected gradient step of size $\rho\eta$. Indeed, for $L_E$-Lipschitz $\nabla E$ and $\eta L_E\leq1$, the effective step size satisfies $\rho\eta(L_E+\lambda)\leq1$, ensuring descent unless equilibrium is reached. Under the same step-size condition, convexity of $E$ makes the gradient step for $E$ nonexpansive, so damping contracts the distance to equilibrium by a factor no greater than $\rho$. Combining this distance bound with smoothness of $F_j$ at its constrained minimizer, we bound the objective gap after $K$ iterations as:
\begin{equation}
F_j(\mathbf{x}_j^{K})-F_j(\mathbf{x}_j^{*})\leq\tfrac{1}{2}(L_E+\lambda)\rho^{2K}\|\mathbf{x}_j^0-\mathbf{x}_j^{*}\|_2^2.
\label{eq:gap}
\end{equation}
Thus, successive corrections progressively reduce the objective gap without altering the measurement-determined component (Fig.~\ref{fig:geometry}). More generally, $q_j<1$ ensures that the unnormalized fixed-point residual contracts by a factor no greater than $q_j$, irrespective of whether the correction head admits an energy-based representation.

\textbf{Error propagation.} The preceding analysis characterizes refinement within a single adapter under a fixed conditioning. Across adapters, however, each reconstruction state both initializes and conditions subsequent refinement, providing two pathways for error propagation. To distinguish these effects, we first characterize the error in computing each local equilibrium using the normalized fixed-point residual:
\begin{equation}
\varepsilon_j^t=\frac{\|\Phi_j(\mathbf{x}_j^t)-\mathbf{x}_j^t\|_2}{\|\mathbf{x}_j^t\|_2+\epsilon},
\label{eq:equilibrium_residual}
\end{equation}
where $\epsilon$$>$$0$ prevents division by zero. Under Eq.~\ref{eq:contraction_condition} with $q_j$$<$$1$, we can relate the magnitude of the next update to the remaining distance to equilibrium as:
\begin{align}
(1-q_j)\|\mathbf{x}_j^t-\mathbf{x}_j^{*}\|_2 &\leq \|\Phi_j(\mathbf{x}_j^t)-\mathbf{x}_j^t\|_2\nonumber\\
&\leq (1+q_j)\|\mathbf{x}_j^t-\mathbf{x}_j^{*}\|_2.
\label{eq:residual_bracket}
\end{align}
Thus, computing the equilibrium to $\varepsilon_j^t\leq\tau$ bounds the local error $\delta_j=\|\mathbf{x}_j^t-\mathbf{x}_j^{*}\|_2$ relative to the equilibrium under its actual conditioning by $\tau(\|\mathbf{x}_j^t\|_2+\epsilon)/(1-q_j)$.

We next examine how errors in preceding reconstruction states affect the equilibrium through the conditioning. Suppose $\mathcal{G}_{\phi}$ is $L_h$-Lipschitz in its conditioning and the conditioning in Eq.~\ref{eq:conditioning} is $L_{\mathcal{B}}$-Lipschitz in the preceding equilibrium state. Under the contraction condition, comparing the fixed-point relations for two equilibria $\mathbf{x}_j^{*}$ and $\bar{\mathbf{x}}_j^{*}$ obtained under respective conditionings $\mathbf{h}_j$ and $\bar{\mathbf{h}}_j$ for the same acquisition yields:
\begin{equation}
\|\mathbf{x}_j^{*}-\bar{\mathbf{x}}_j^{*}\|_2\leq\frac{\rho\eta L_h}{1-q_j}\|\mathbf{h}_j-\bar{\mathbf{h}}_j\|_2.
\label{eq:conditioning_stability}
\end{equation}
Since the conditioning depends on the preceding reconstruction, this result allows us to bound the error propagated between adapters. Let $e_j$ denote the error in the computed state relative to the state obtained by solving each adapter to equilibrium. Accounting for both the propagated error and the accuracy of the current local solve gives:
\begin{equation}
e_j\leq\delta_j+\gamma_j e_{j-1},\qquad \gamma_j=\frac{\rho\eta L_h L_{\mathcal{B}}}{1-q_j}.
\label{eq:propagation}
\end{equation}
The second pathway for error propagation is through the initialization. To quantify how its influence changes during refinement, consider two trajectories with incoming states separated by $e_{j-1}$. Nonexpansiveness of the projection in Eq.~\ref{eq:adapter_initial_state} bounds their initial separation by $\|\mathcal{U}_j\|_2 e_{j-1}$. Applying Eq.~\ref{eq:contraction_condition} over $K$ refinement iterations while accounting for their difference in conditioning yields:
\begin{equation}
\|\mathbf{x}_j^K-\bar{\mathbf{x}}_j^K\|_2\leq\left[q_j^K\|\mathcal{U}_j\|_2+(1-q_j^K)\gamma_j\right]e_{j-1}.
\label{eq:truncated_propagation}
\end{equation}
Importantly, the first term shows that refinement toward equilibrium progressively suppresses error propagation, and the bound reduces to the propagation term of Eq.~\ref{eq:propagation} as $K\to\infty$. Meanwhile, anatomical information recovered at earlier adaptation points continues to guide refinement through the conditioning, with its influence governed by $\gamma_j$ (Fig.~\ref{fig:geometry}b).

% \input{tables/fm_adaptation_woDC}
% \begin{figure*}[t]
% \centering
% \includegraphics[width=0.99\textwidth]{figures/recon_variants.pdf}
% \caption{\textbf{Reconstructions with FM adaptation strategies.} Representative reconstructions at 8$\times$ acceleration for the RadioDINO backbone in \textbf{(a)}~fastMRI and \textbf{(b)}~SKM-TEA. PSNR (dB)/SSIM (\%) of the displayed cross-section are given above each image. Boxes mark the regions magnified in the middle row, arrows point to regions of structural differences, and the bottom row shows absolute error maps.}
% \label{fig:recon-backbones}
% \end{figure*}

\begin{table*}[t]
\centering
\vspace{-0.15cm}
\caption{\textbf{Comparisons against adaptation strategies.} PSNR (dB) and SSIM (\%) of adaptation strategies for each FM, listed as mean$\pm$std across test subjects. A$\rightarrow$B denotes training on A and testing on B. Boldface marks the top-performing strategy for each FM.}
\label{tab:fm-adaptation}
\renewcommand{\arraystretch}{1.12}
\setlength{\tabcolsep}{1.5pt}
\resizebox{0.99\textwidth}{!}{%
\begin{tabular}{@{}cl*{8}{c}@{}}
\toprule
\multirow{3}{*}{\textbf{FM}} & \multirow{3}{*}{\textbf{Method}} & \multicolumn{4}{c}{\textbf{In-domain}} & \multicolumn{4}{c}{\textbf{Cross-dataset}} \\[-2pt]
\cmidrule(lr){3-6}\cmidrule(lr){7-10}
& & \multicolumn{2}{c}{fastMRI} & \multicolumn{2}{c}{SKM-TEA} & \multicolumn{2}{c}{SKM-TEA$\rightarrow$fastMRI} & \multicolumn{2}{c}{fastMRI$\rightarrow$SKM-TEA} \\[-2pt]
\cmidrule(lr){3-4}\cmidrule(lr){5-6}\cmidrule(lr){7-8}\cmidrule(lr){9-10}
& & $4\times$ & $8\times$ & $4\times$ & $8\times$ & $4\times$ & $8\times$ & $4\times$ & $8\times$ \\[-1pt]
\midrule
%& Zero-shot & 9.5{\scriptsize$\pm$6.2}\,/\,58.1{\scriptsize$\pm$9.7} & 10.1{\scriptsize$\pm$6.1}\,/\,58.4{\scriptsize$\pm$9.7} & 3.3{\scriptsize$\pm$5.4}\,/\,3.6{\scriptsize$\pm$5.1} & 4.5{\scriptsize$\pm$5.2}\,/\,4.5{\scriptsize$\pm$5.6} & 9.5{\scriptsize$\pm$6.2}\,/\,58.1{\scriptsize$\pm$9.7} & 10.1{\scriptsize$\pm$6.1}\,/\,58.4{\scriptsize$\pm$9.7} & 3.3{\scriptsize$\pm$5.4}\,/\,3.6{\scriptsize$\pm$5.1} & 4.5{\scriptsize$\pm$5.2}\,/\,4.5{\scriptsize$\pm$5.6} \\
& FT & 38.8{\scriptsize$\pm$3.0}\,/\,97.1{\scriptsize$\pm$1.8} & 36.7{\scriptsize$\pm$2.4}\,/\,95.6{\scriptsize$\pm$2.7} & 27.1{\scriptsize$\pm$1.1}\,/\,75.4{\scriptsize$\pm$2.4} & 26.9{\scriptsize$\pm$1.1}\,/\,70.3{\scriptsize$\pm$2.9} & 31.3{\scriptsize$\pm$1.9}\,/\,91.6{\scriptsize$\pm$2.4} & 31.0{\scriptsize$\pm$2.0}\,/\,90.8{\scriptsize$\pm$3.0} & 28.6{\scriptsize$\pm$0.9}\,/\,77.2{\scriptsize$\pm$1.8} & 25.8{\scriptsize$\pm$1.4}\,/\,70.2{\scriptsize$\pm$2.9} \\
& LoRA & 29.0{\scriptsize$\pm$2.3}\,/\,87.2{\scriptsize$\pm$5.3} & 28.8{\scriptsize$\pm$2.4}\,/\,86.9{\scriptsize$\pm$5.3} & 24.7{\scriptsize$\pm$1.0}\,/\,54.2{\scriptsize$\pm$4.0} & 24.5{\scriptsize$\pm$1.0}\,/\,53.3{\scriptsize$\pm$4.1} & 24.6{\scriptsize$\pm$2.5}\,/\,77.0{\scriptsize$\pm$6.8} & 24.4{\scriptsize$\pm$2.5}\,/\,76.9{\scriptsize$\pm$6.9} & 20.4{\scriptsize$\pm$0.9}\,/\,40.4{\scriptsize$\pm$2.9} & 20.6{\scriptsize$\pm$0.9}\,/\,40.5{\scriptsize$\pm$2.9} \\
& Unrolled-FT & 39.9{\scriptsize$\pm$3.1}\,/\,96.7{\scriptsize$\pm$1.9} & 36.8{\scriptsize$\pm$2.8}\,/\,94.6{\scriptsize$\pm$3.0} & 31.2{\scriptsize$\pm$1.2}\,/\,82.0{\scriptsize$\pm$2.0} & 29.3{\scriptsize$\pm$1.2}\,/\,74.3{\scriptsize$\pm$2.8} & 39.3{\scriptsize$\pm$2.9}\,/\,96.8{\scriptsize$\pm$2.0} & 36.7{\scriptsize$\pm$2.8}\,/\,95.1{\scriptsize$\pm$3.0} & 25.9{\scriptsize$\pm$0.9}\,/\,70.8{\scriptsize$\pm$2.8} & 21.5{\scriptsize$\pm$0.8}\,/\,58.0{\scriptsize$\pm$2.8} \\
& Unrolled-LoRA & 37.3{\scriptsize$\pm$2.6}\,/\,95.9{\scriptsize$\pm$2.7} & 35.0{\scriptsize$\pm$2.5}\,/\,94.0{\scriptsize$\pm$3.6} & 30.0{\scriptsize$\pm$1.0}\,/\,78.8{\scriptsize$\pm$2.2} & 28.2{\scriptsize$\pm$1.0}\,/\,70.4{\scriptsize$\pm$2.9} & 36.7{\scriptsize$\pm$2.6}\,/\,95.5{\scriptsize$\pm$2.6} & 34.2{\scriptsize$\pm$2.4}\,/\,93.2{\scriptsize$\pm$3.5} & 29.4{\scriptsize$\pm$1.1}\,/\,76.7{\scriptsize$\pm$2.4} & 27.4{\scriptsize$\pm$1.1}\,/\,67.0{\scriptsize$\pm$3.3} \\
\cmidrule(l){2-10}
\rowcolor{gray!12}
\cellcolor{white}\multirow{-6}{*}{\rotatebox[origin=c]{90}{\textit{RadioDINO}}} & LEAF-MRI & \textbf{47.8}{\scriptsize$\pm$4.3}\,/\,\textbf{99.3}{\scriptsize$\pm$0.7} & \textbf{40.7}{\scriptsize$\pm$3.5}\,/\,\textbf{97.4}{\scriptsize$\pm$2.1} & \textbf{36.4}{\scriptsize$\pm$1.3}\,/\,\textbf{94.2}{\scriptsize$\pm$0.7} & \textbf{31.6}{\scriptsize$\pm$1.1}\,/\,\textbf{84.5}{\scriptsize$\pm$1.7} & \textbf{46.6}{\scriptsize$\pm$4.1}\,/\,\textbf{99.1}{\scriptsize$\pm$0.8} & \textbf{39.8}{\scriptsize$\pm$3.3}\,/\,\textbf{97.1}{\scriptsize$\pm$2.0} & \textbf{35.2}{\scriptsize$\pm$1.3}\,/\,\textbf{92.9}{\scriptsize$\pm$0.9} & \textbf{30.5}{\scriptsize$\pm$1.1}\,/\,\textbf{81.6}{\scriptsize$\pm$1.9} \\
\midrule
%& Zero-shot & 19.3{\scriptsize$\pm$2.0}\,/\,65.4{\scriptsize$\pm$8.6} & 19.3{\scriptsize$\pm$2.0}\,/\,65.4{\scriptsize$\pm$8.7} & 14.0{\scriptsize$\pm$1.6}\,/\,25.0{\scriptsize$\pm$4.3} & 14.1{\scriptsize$\pm$1.6}\,/\,25.1{\scriptsize$\pm$4.4} & 19.3{\scriptsize$\pm$2.0}\,/\,65.4{\scriptsize$\pm$8.6} & 19.3{\scriptsize$\pm$2.0}\,/\,65.4{\scriptsize$\pm$8.7} & 14.0{\scriptsize$\pm$1.6}\,/\,25.0{\scriptsize$\pm$4.3} & 14.1{\scriptsize$\pm$1.6}\,/\,25.1{\scriptsize$\pm$4.4} \\
& FT & 33.0{\scriptsize$\pm$2.3}\,/\,92.5{\scriptsize$\pm$3.8} & 32.7{\scriptsize$\pm$2.4}\,/\,92.0{\scriptsize$\pm$4.0} & 27.8{\scriptsize$\pm$1.0}\,/\,66.8{\scriptsize$\pm$3.4} & 27.4{\scriptsize$\pm$1.0}\,/\,64.8{\scriptsize$\pm$3.5} & 29.8{\scriptsize$\pm$2.3}\,/\,87.2{\scriptsize$\pm$3.7} & 29.0{\scriptsize$\pm$2.4}\,/\,85.6{\scriptsize$\pm$4.0} & 16.9{\scriptsize$\pm$1.3}\,/\,31.4{\scriptsize$\pm$3.5} & 24.2{\scriptsize$\pm$0.9}\,/\,55.7{\scriptsize$\pm$3.0} \\
& LoRA & 20.2{\scriptsize$\pm$1.9}\,/\,67.8{\scriptsize$\pm$7.5} & 20.2{\scriptsize$\pm$1.9}\,/\,67.7{\scriptsize$\pm$7.5} & 25.8{\scriptsize$\pm$0.9}\,/\,57.8{\scriptsize$\pm$3.8} & 25.7{\scriptsize$\pm$0.9}\,/\,56.9{\scriptsize$\pm$3.9} & 23.5{\scriptsize$\pm$2.5}\,/\,73.1{\scriptsize$\pm$6.9} & 23.7{\scriptsize$\pm$2.5}\,/\,73.2{\scriptsize$\pm$7.2} & 16.5{\scriptsize$\pm$1.3}\,/\,27.9{\scriptsize$\pm$3.8} & 16.5{\scriptsize$\pm$1.3}\,/\,27.8{\scriptsize$\pm$3.9} \\
& Unrolled-FT & 37.7{\scriptsize$\pm$2.7}\,/\,96.2{\scriptsize$\pm$2.5} & 35.6{\scriptsize$\pm$2.6}\,/\,94.6{\scriptsize$\pm$3.4} & 30.3{\scriptsize$\pm$1.1}\,/\,80.1{\scriptsize$\pm$2.1} & 28.6{\scriptsize$\pm$1.0}\,/\,72.4{\scriptsize$\pm$2.8} & 37.1{\scriptsize$\pm$2.7}\,/\,95.8{\scriptsize$\pm$2.4} & 34.5{\scriptsize$\pm$2.6}\,/\,93.7{\scriptsize$\pm$3.4} & 29.4{\scriptsize$\pm$1.1}\,/\,77.1{\scriptsize$\pm$2.3} & 27.4{\scriptsize$\pm$1.1}\,/\,68.1{\scriptsize$\pm$3.0} \\
& Unrolled-LoRA & 37.3{\scriptsize$\pm$2.7}\,/\,96.0{\scriptsize$\pm$2.5} & 35.0{\scriptsize$\pm$2.6}\,/\,94.1{\scriptsize$\pm$3.4} & 30.0{\scriptsize$\pm$1.1}\,/\,79.3{\scriptsize$\pm$2.1} & 28.2{\scriptsize$\pm$1.0}\,/\,71.3{\scriptsize$\pm$2.8} & 36.7{\scriptsize$\pm$2.7}\,/\,95.5{\scriptsize$\pm$2.4} & 34.1{\scriptsize$\pm$2.5}\,/\,93.0{\scriptsize$\pm$3.4} & 29.4{\scriptsize$\pm$1.1}\,/\,77.3{\scriptsize$\pm$2.3} & 27.4{\scriptsize$\pm$1.1}\,/\,68.5{\scriptsize$\pm$2.9} \\
\cmidrule(l){2-10}
\rowcolor{gray!12}
\cellcolor{white}\multirow{-6}{*}{\rotatebox[origin=c]{90}{\textit{BiomedCLIP}}} & LEAF-MRI & \textbf{47.9}{\scriptsize$\pm$4.3}\,/\,\textbf{99.3}{\scriptsize$\pm$0.8} & \textbf{40.5}{\scriptsize$\pm$3.4}\,/\,\textbf{97.4}{\scriptsize$\pm$2.1} & \textbf{36.4}{\scriptsize$\pm$1.3}\,/\,\textbf{94.3}{\scriptsize$\pm$0.7} & \textbf{31.7}{\scriptsize$\pm$1.1}\,/\,\textbf{84.6}{\scriptsize$\pm$1.7} & \textbf{46.7}{\scriptsize$\pm$4.1}\,/\,\textbf{99.1}{\scriptsize$\pm$0.8} & \textbf{39.2}{\scriptsize$\pm$2.9}\,/\,\textbf{96.6}{\scriptsize$\pm$1.9} & \textbf{35.2}{\scriptsize$\pm$1.3}\,/\,\textbf{93.0}{\scriptsize$\pm$0.9} & \textbf{30.8}{\scriptsize$\pm$1.2}\,/\,\textbf{82.4}{\scriptsize$\pm$2.0} \\
\midrule
%& Zero-shot & 18.2{\scriptsize$\pm$2.1}\,/\,60.8{\scriptsize$\pm$7.9} & 18.1{\scriptsize$\pm$2.0}\,/\,60.4{\scriptsize$\pm$7.6} & 7.1{\scriptsize$\pm$2.0}\,/\,2.7{\scriptsize$\pm$1.2} & 5.4{\scriptsize$\pm$2.3}\,/\,2.1{\scriptsize$\pm$0.9} & 18.2{\scriptsize$\pm$2.1}\,/\,60.8{\scriptsize$\pm$7.9} & 18.1{\scriptsize$\pm$2.0}\,/\,60.4{\scriptsize$\pm$7.6} & 7.1{\scriptsize$\pm$2.0}\,/\,2.7{\scriptsize$\pm$1.2} & 5.4{\scriptsize$\pm$2.3}\,/\,2.1{\scriptsize$\pm$0.9} \\
& FT & 33.3{\scriptsize$\pm$2.3}\,/\,93.1{\scriptsize$\pm$3.4} & 33.0{\scriptsize$\pm$2.4}\,/\,92.5{\scriptsize$\pm$3.6} & 28.0{\scriptsize$\pm$1.0}\,/\,68.7{\scriptsize$\pm$3.2} & 27.6{\scriptsize$\pm$1.0}\,/\,66.0{\scriptsize$\pm$3.4} & 30.9{\scriptsize$\pm$1.9}\,/\,89.8{\scriptsize$\pm$3.2} & 30.4{\scriptsize$\pm$1.9}\,/\,88.9{\scriptsize$\pm$3.5} & 24.9{\scriptsize$\pm$0.9}\,/\,61.9{\scriptsize$\pm$3.1} & 24.5{\scriptsize$\pm$0.9}\,/\,59.4{\scriptsize$\pm$3.2} \\
& LoRA & 30.9{\scriptsize$\pm$2.3}\,/\,90.0{\scriptsize$\pm$4.1} & 30.7{\scriptsize$\pm$2.3}\,/\,89.6{\scriptsize$\pm$4.3} & 26.4{\scriptsize$\pm$0.9}\,/\,60.4{\scriptsize$\pm$3.6} & 25.8{\scriptsize$\pm$0.9}\,/\,57.3{\scriptsize$\pm$3.7} & 27.7{\scriptsize$\pm$2.1}\,/\,84.8{\scriptsize$\pm$4.0} & 26.6{\scriptsize$\pm$1.9}\,/\,81.3{\scriptsize$\pm$4.2} & 22.9{\scriptsize$\pm$0.8}\,/\,53.6{\scriptsize$\pm$3.3} & 22.7{\scriptsize$\pm$0.7}\,/\,51.3{\scriptsize$\pm$2.8} \\
& Unrolled-FT & 37.4{\scriptsize$\pm$2.8}\,/\,96.0{\scriptsize$\pm$2.4} & 35.2{\scriptsize$\pm$2.7}\,/\,94.4{\scriptsize$\pm$3.4} & 30.2{\scriptsize$\pm$1.1}\,/\,80.1{\scriptsize$\pm$2.1} & 28.5{\scriptsize$\pm$1.0}\,/\,72.4{\scriptsize$\pm$2.8} & 37.0{\scriptsize$\pm$2.7}\,/\,95.7{\scriptsize$\pm$2.4} & 34.3{\scriptsize$\pm$2.4}\,/\,93.5{\scriptsize$\pm$3.4} & 29.5{\scriptsize$\pm$1.1}\,/\,77.4{\scriptsize$\pm$2.1} & 27.4{\scriptsize$\pm$1.0}\,/\,68.2{\scriptsize$\pm$2.8} \\
& Unrolled-LoRA & 36.8{\scriptsize$\pm$2.7}\,/\,95.7{\scriptsize$\pm$2.5} & 34.3{\scriptsize$\pm$2.5}\,/\,93.6{\scriptsize$\pm$3.4} & 29.9{\scriptsize$\pm$1.1}\,/\,79.0{\scriptsize$\pm$2.1} & 28.1{\scriptsize$\pm$1.0}\,/\,70.8{\scriptsize$\pm$2.8} & 36.6{\scriptsize$\pm$2.7}\,/\,95.5{\scriptsize$\pm$2.5} & 34.1{\scriptsize$\pm$2.5}\,/\,93.2{\scriptsize$\pm$3.4} & 27.5{\scriptsize$\pm$0.9}\,/\,75.5{\scriptsize$\pm$2.0} & 26.7{\scriptsize$\pm$1.0}\,/\,68.0{\scriptsize$\pm$2.7} \\
\cmidrule(l){2-10}
\rowcolor{gray!12}
\cellcolor{white}\multirow{-6}{*}{\rotatebox[origin=c]{90}{\textit{MedSigLIP}}} & LEAF-MRI & \textbf{47.7}{\scriptsize$\pm$4.0}\,/\,\textbf{99.3}{\scriptsize$\pm$0.8} & \textbf{41.1}{\scriptsize$\pm$3.3}\,/\,\textbf{97.4}{\scriptsize$\pm$2.0} & \textbf{36.0}{\scriptsize$\pm$1.3}\,/\,\textbf{93.6}{\scriptsize$\pm$0.8} & \textbf{31.5}{\scriptsize$\pm$1.2}\,/\,\textbf{83.8}{\scriptsize$\pm$1.8} & \textbf{46.8}{\scriptsize$\pm$4.0}\,/\,\textbf{99.2}{\scriptsize$\pm$0.8} & \textbf{40.1}{\scriptsize$\pm$3.3}\,/\,\textbf{97.3}{\scriptsize$\pm$2.1} & \textbf{35.0}{\scriptsize$\pm$1.4}\,/\,\textbf{92.3}{\scriptsize$\pm$1.0} & \textbf{30.3}{\scriptsize$\pm$1.2}\,/\,\textbf{80.6}{\scriptsize$\pm$2.2} \\
\bottomrule
\end{tabular}%
}
\end{table*}

\begin{figure*}[t]
\centering
\includegraphics[width=0.89\textwidth]{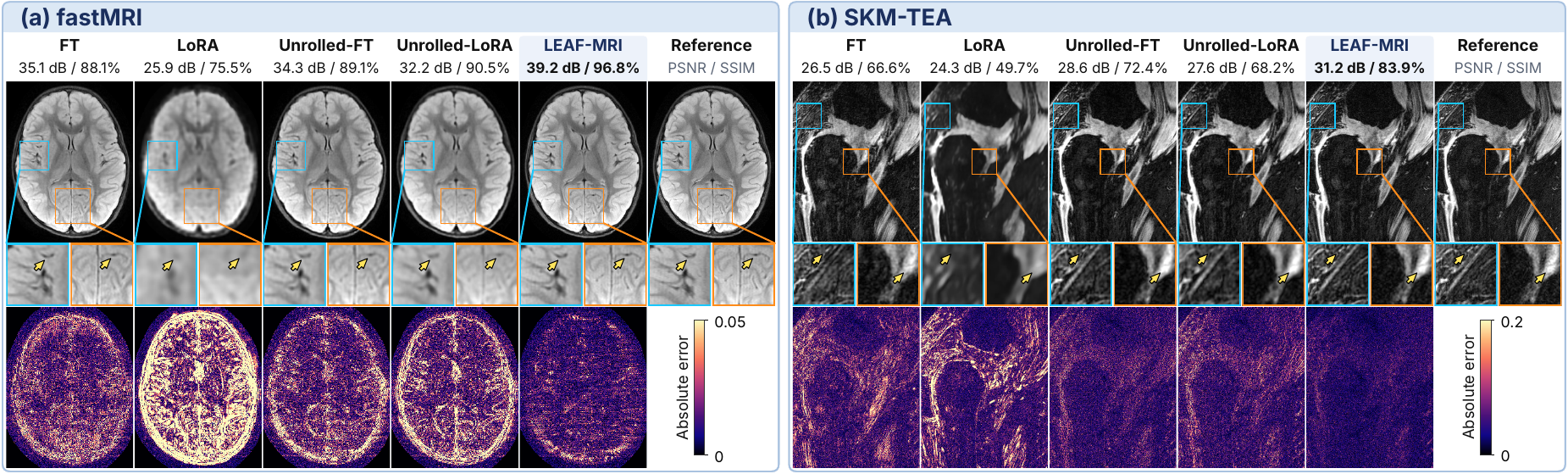}
\caption{\textbf{Reconstructions with FM adaptation strategies.} Representative reconstructions at 8$\times$ acceleration for the RadioDINO backbone in \textbf{(a)}~fastMRI and \textbf{(b)}~SKM-TEA. PSNR (dB)/SSIM (\%) of the displayed cross-section are given above each image. Boxes mark the regions magnified in the middle row, arrows point to regions of structural differences, and the bottom row shows absolute error maps.}
\label{fig:recon-backbones}
\end{figure*}

\subsubsection{\underline{Adaptation Procedure}}
To jointly train the local equilibrium adapters without storing successive refinement states, gradients of the reconstruction loss in Eq.~\ref{eq:adaptation_objective} are computed through each equilibrium by implicit differentiation \cite{bai2019deep,gilton2021deep}. Since the measurement constraint is fixed, variations in the equilibrium induced by changes in trainable parameters lie in $\operatorname{null}(\mathcal{A}_j)$, yielding the restricted Jacobian:
\begin{equation}
\mathcal{J}_{j}(\mathbf{x})=\rho\mathcal{P}_{\mathrm{N},j}\!\left(\mathbf{I}+\eta\frac{\partial\mathcal{G}_{\phi}(\mathbf{x};\mathbf{h}_j)}{\partial\mathbf{x}}\right)\mathcal{P}_{\mathrm{N},j}.
\label{eq:equilibrium_jacobian}
\end{equation}
Implicit differentiation relates changes in the adapter parameters or conditioning to the induced changes in the equilibrium through $(\mathbf{I}-\mathcal{J}_j^{*})^{-1}$, where $\mathcal{J}_j^{*}=\mathcal{J}_j(\mathbf{x}_j^{*})$. Under the contraction condition, $\|\mathcal{J}_j(\mathbf{x})\|_2\leq q_j<1$, ensuring that this inverse exists. To compute gradients without evaluating the inverse, we solve the following adjoint system given $\mathbf{g}_j=\nabla_{\mathbf{x}_j^{*}}\mathcal{L}_{\mathrm{rec}}$:
\begin{equation}
(\mathbf{I}-\mathcal{J}_j^{*})^{T}\mathbf{v}_j=\mathcal{P}_{\mathrm{N},j}\mathbf{g}_j
\label{eq:adjoint_system}
\end{equation}
The gradient contribution from adapter $j$ with respect to a parameter or conditioning variable $\omega$ is then given by:
\begin{equation}
\nabla_{\omega}\mathcal{L}_{\mathrm{rec}}=\left(\frac{\partial\Phi_j(\mathbf{x}_j^{*})}{\partial\omega}\right)^{T}\mathbf{v}_j.
\label{eq:implicit_gradient}
\end{equation}
The derivative is evaluated at fixed $\mathbf{x}_j^{*}$ using real and imaginary image channels. Gradients propagate through the conditioning and preceding equilibria, with contributions to shared parameters accumulated across adapters.

\begin{table*}[t]
\centering
\vspace{-0.15cm}
\caption{\textbf{Comparisons against reconstruction methods.} PSNR (dB) and SSIM (\%) of task-specific and FM-based baselines, and LEAF-MRI applied on three FM backbones ($^a$: RadioDINO, $^b$: BiomedCLIP, $^c$: MedSigLIP). Boldface marks the best-performing methods, excluding comparisons among LEAF-MRI variants.}
\label{tab:recon-comparison}
\renewcommand{\arraystretch}{1.12}
\setlength{\tabcolsep}{1.5pt}
\resizebox{0.99\textwidth}{!}{%
\begin{tabular}{@{}cl*{8}{c}@{}}
\toprule
\multirow{3}{*}{\textbf{Type}} & \multirow{3}{*}{\textbf{Method}} & \multicolumn{4}{c}{\textbf{In-domain}} & \multicolumn{4}{c}{\textbf{Cross-dataset}} \\[-2pt]
\cmidrule(lr){3-6}\cmidrule(lr){7-10}
& & \multicolumn{2}{c}{fastMRI} & \multicolumn{2}{c}{SKM-TEA} & \multicolumn{2}{c}{SKM-TEA$\rightarrow$fastMRI} & \multicolumn{2}{c}{fastMRI$\rightarrow$SKM-TEA} \\[-2pt]
\cmidrule(lr){3-4}\cmidrule(lr){5-6}\cmidrule(lr){7-8}\cmidrule(lr){9-10}
& & $4\times$ & $8\times$ & $4\times$ & $8\times$ & $4\times$ & $8\times$ & $4\times$ & $8\times$ \\[-1pt]
\midrule
& LORAKS & 36.5{\scriptsize$\pm$4.3}\,/\,94.6{\scriptsize$\pm$3.6} & 34.9{\scriptsize$\pm$3.8}\,/\,92.8{\scriptsize$\pm$4.1} & 20.6{\scriptsize$\pm$1.3}\,/\,62.6{\scriptsize$\pm$3.2} & 20.1{\scriptsize$\pm$1.3}\,/\,55.9{\scriptsize$\pm$3.5} & 36.5{\scriptsize$\pm$4.3}\,/\,94.6{\scriptsize$\pm$3.6} & 34.9{\scriptsize$\pm$3.8}\,/\,92.8{\scriptsize$\pm$4.1} & 20.6{\scriptsize$\pm$1.3}\,/\,62.6{\scriptsize$\pm$3.2} & 20.1{\scriptsize$\pm$1.3}\,/\,55.9{\scriptsize$\pm$3.5} \\
& MoDL & 42.3{\scriptsize$\pm$3.4}\,/\,97.5{\scriptsize$\pm$1.9} & 37.8{\scriptsize$\pm$2.9}\,/\,95.0{\scriptsize$\pm$3.0} & 31.8{\scriptsize$\pm$1.3}\,/\,84.7{\scriptsize$\pm$1.9} & 29.0{\scriptsize$\pm$1.1}\,/\,73.5{\scriptsize$\pm$2.7} & 40.4{\scriptsize$\pm$2.9}\,/\,97.2{\scriptsize$\pm$1.5} & 34.9{\scriptsize$\pm$3.1}\,/\,93.4{\scriptsize$\pm$3.2} & 23.9{\scriptsize$\pm$1.2}\,/\,57.6{\scriptsize$\pm$3.7} & 28.2{\scriptsize$\pm$1.3}\,/\,72.6{\scriptsize$\pm$3.0} \\
& Equivar PnP & 43.3{\scriptsize$\pm$3.6}\,/\,98.5{\scriptsize$\pm$1.2} & 38.4{\scriptsize$\pm$3.1}\,/\,96.5{\scriptsize$\pm$2.3} & 32.9{\scriptsize$\pm$1.1}\,/\,87.2{\scriptsize$\pm$1.6} & 29.9{\scriptsize$\pm$1.0}\,/\,77.6{\scriptsize$\pm$2.2} & 43.3{\scriptsize$\pm$3.6}\,/\,98.5{\scriptsize$\pm$1.2} & 38.4{\scriptsize$\pm$3.1}\,/\,96.5{\scriptsize$\pm$2.3} & 32.9{\scriptsize$\pm$1.1}\,/\,87.2{\scriptsize$\pm$1.6} & 29.9{\scriptsize$\pm$1.0}\,/\,77.6{\scriptsize$\pm$2.2} \\
& SSDiffRecon & 43.9{\scriptsize$\pm$3.3}\,/\,98.3{\scriptsize$\pm$1.3} & 39.3{\scriptsize$\pm$3.0}\,/\,96.1{\scriptsize$\pm$2.4} & 32.9{\scriptsize$\pm$1.3}\,/\,87.1{\scriptsize$\pm$1.8} & 29.9{\scriptsize$\pm$1.2}\,/\,77.6{\scriptsize$\pm$2.6} & 43.2{\scriptsize$\pm$3.2}\,/\,98.4{\scriptsize$\pm$1.2} & 38.5{\scriptsize$\pm$3.0}\,/\,96.3{\scriptsize$\pm$2.5} & 29.7{\scriptsize$\pm$1.1}\,/\,83.1{\scriptsize$\pm$2.1} & 26.2{\scriptsize$\pm$0.8}\,/\,74.0{\scriptsize$\pm$2.8} \\
& DSFormer & 44.0{\scriptsize$\pm$3.4}\,/\,98.5{\scriptsize$\pm$1.2} & 40.0{\scriptsize$\pm$3.1}\,/\,96.4{\scriptsize$\pm$2.4} & 33.2{\scriptsize$\pm$1.3}\,/\,88.0{\scriptsize$\pm$1.6} & 30.7{\scriptsize$\pm$1.2}\,/\,79.8{\scriptsize$\pm$2.4} & 42.0{\scriptsize$\pm$2.6}\,/\,98.1{\scriptsize$\pm$1.2} & 37.9{\scriptsize$\pm$2.1}\,/\,94.3{\scriptsize$\pm$1.9} & 30.8{\scriptsize$\pm$1.3}\,/\,84.9{\scriptsize$\pm$2.0} & 27.7{\scriptsize$\pm$1.3}\,/\,75.7{\scriptsize$\pm$2.9} \\
\multirow{-6}{*}{\rotatebox[origin=c]{90}{\footnotesize\textit{Task-specific}}} & MambaRoll & 46.1{\scriptsize$\pm$3.9}\,/\,98.9{\scriptsize$\pm$1.1} & 40.1{\scriptsize$\pm$3.2}\,/\,97.0{\scriptsize$\pm$2.4} & 34.7{\scriptsize$\pm$1.3}\,/\,91.6{\scriptsize$\pm$1.2} & 31.0{\scriptsize$\pm$1.2}\,/\,82.0{\scriptsize$\pm$2.1} & 44.5{\scriptsize$\pm$3.5}\,/\,98.8{\scriptsize$\pm$1.0} & 38.1{\scriptsize$\pm$2.4}\,/\,94.7{\scriptsize$\pm$1.9} & 29.1{\scriptsize$\pm$1.3}\,/\,80.3{\scriptsize$\pm$3.1} & 27.4{\scriptsize$\pm$1.2}\,/\,72.5{\scriptsize$\pm$3.6} \\
\midrule
& RAM & 42.7{\scriptsize$\pm$2.7}\,/\,97.5{\scriptsize$\pm$0.8} & 38.8{\scriptsize$\pm$2.8}\,/\,95.7{\scriptsize$\pm$2.1} & 34.3{\scriptsize$\pm$1.1}\,/\,91.0{\scriptsize$\pm$0.8} & 30.6{\scriptsize$\pm$1.1}\,/\,80.9{\scriptsize$\pm$1.7} & 42.7{\scriptsize$\pm$2.7}\,/\,97.5{\scriptsize$\pm$0.8} & 38.8{\scriptsize$\pm$2.8}\,/\,95.7{\scriptsize$\pm$2.1} & 34.3{\scriptsize$\pm$1.1}\,/\,91.0{\scriptsize$\pm$0.8} & 30.6{\scriptsize$\pm$1.1}\,/\,80.9{\scriptsize$\pm$1.7} \\
& VL-guided & 44.0{\scriptsize$\pm$5.2}\,/\,98.2{\scriptsize$\pm$1.6} & 38.5{\scriptsize$\pm$3.8}\,/\,96.3{\scriptsize$\pm$2.6} & 32.9{\scriptsize$\pm$1.2}\,/\,88.7{\scriptsize$\pm$1.2} & 29.5{\scriptsize$\pm$1.1}\,/\,77.8{\scriptsize$\pm$2.2} & 43.5{\scriptsize$\pm$5.2}\,/\,98.3{\scriptsize$\pm$1.3} & 38.2{\scriptsize$\pm$3.8}\,/\,96.4{\scriptsize$\pm$2.4} & 32.1{\scriptsize$\pm$1.2}\,/\,87.3{\scriptsize$\pm$1.4} & 29.2{\scriptsize$\pm$1.1}\,/\,76.2{\scriptsize$\pm$2.4} \\
\multirow{-3}{*}[2pt]{\rotatebox[origin=c]{90}{\footnotesize\textit{FM-based}}}& FM-Recon & 45.1{\scriptsize$\pm$3.6}\,/\,98.7{\scriptsize$\pm$1.2} & 40.1{\scriptsize$\pm$3.1}\,/\,96.7{\scriptsize$\pm$2.4} & 33.4{\scriptsize$\pm$1.3}\,/\,88.5{\scriptsize$\pm$1.6} & 25.0{\scriptsize$\pm$0.8}\,/\,55.1{\scriptsize$\pm$2.5} & 40.9{\scriptsize$\pm$1.8}\,/\,97.2{\scriptsize$\pm$1.2} & 24.8{\scriptsize$\pm$2.6}\,/\,72.1{\scriptsize$\pm$7.6} & 28.7{\scriptsize$\pm$0.7}\,/\,74.9{\scriptsize$\pm$1.3} & 27.9{\scriptsize$\pm$0.8}\,/\,67.4{\scriptsize$\pm$1.7} \\
\midrule
\rowcolor{gray!12}
\cellcolor{white} & LEAF-MRI\SP{a} & \textbf{47.8}{\scriptsize$\pm$4.3}\,/\,\textbf{99.3}{\scriptsize$\pm$0.7} & \textbf{40.7}{\scriptsize$\pm$3.5}\,/\,\textbf{97.4}{\scriptsize$\pm$2.1} & \textbf{36.4}{\scriptsize$\pm$1.3}\,/\,\textbf{94.2}{\scriptsize$\pm$0.7} & \textbf{31.6}{\scriptsize$\pm$1.1}\,/\,\textbf{84.5}{\scriptsize$\pm$1.7} & \textbf{46.6}{\scriptsize$\pm$4.1}\,/\,\textbf{99.1}{\scriptsize$\pm$0.8} & \textbf{39.8}{\scriptsize$\pm$3.3}\,/\,\textbf{97.1}{\scriptsize$\pm$2.0} & \textbf{35.2}{\scriptsize$\pm$1.3}\,/\,\textbf{92.9}{\scriptsize$\pm$0.9} & 30.5{\scriptsize$\pm$1.1}\,/\,\textbf{81.6}{\scriptsize$\pm$1.9} \\
\rowcolor{gray!12}
\cellcolor{white} & LEAF-MRI\SP{b} & \textbf{47.9}{\scriptsize$\pm$4.3}\,/\,\textbf{99.3}{\scriptsize$\pm$0.8} & \textbf{40.5}{\scriptsize$\pm$3.4}\,/\,\textbf{97.4}{\scriptsize$\pm$2.1} & \textbf{36.4}{\scriptsize$\pm$1.3}\,/\,\textbf{94.3}{\scriptsize$\pm$0.7} & \textbf{31.7}{\scriptsize$\pm$1.1}\,/\,\textbf{84.6}{\scriptsize$\pm$1.7} & \textbf{46.7}{\scriptsize$\pm$4.1}\,/\,\textbf{99.1}{\scriptsize$\pm$0.8} & \textbf{39.2}{\scriptsize$\pm$2.9}\,/\,\textbf{96.6}{\scriptsize$\pm$1.9} & \textbf{35.2}{\scriptsize$\pm$1.3}\,/\,\textbf{93.0}{\scriptsize$\pm$0.9} & \textbf{30.8}{\scriptsize$\pm$1.2}\,/\,\textbf{82.4}{\scriptsize$\pm$2.0} \\
\rowcolor{gray!12}
\cellcolor{white}\multirow{-3}{*}{\rotatebox[origin=c]{90}{\footnotesize\textit{}}} & LEAF-MRI\SP{c} & \textbf{47.7}{\scriptsize$\pm$4.0}\,/\,\textbf{99.3}{\scriptsize$\pm$0.8} & \textbf{41.1}{\scriptsize$\pm$3.3}\,/\,\textbf{97.4}{\scriptsize$\pm$2.0} & \textbf{36.0}{\scriptsize$\pm$1.3}\,/\,\textbf{93.6}{\scriptsize$\pm$0.8} & \textbf{31.5}{\scriptsize$\pm$1.2}\,/\,\textbf{83.8}{\scriptsize$\pm$1.8} & \textbf{46.8}{\scriptsize$\pm$4.0}\,/\,\textbf{99.2}{\scriptsize$\pm$0.8} & \textbf{40.1}{\scriptsize$\pm$3.3}\,/\,\textbf{97.3}{\scriptsize$\pm$2.1} & \textbf{35.0}{\scriptsize$\pm$1.4}\,/\,\textbf{92.3}{\scriptsize$\pm$1.0} & 30.3{\scriptsize$\pm$1.2}\,/\,80.6{\scriptsize$\pm$2.2} \\
\bottomrule
\end{tabular}%
}
\end{table*}

\section{Methods}

\subsection{Experimental Procedures}

\textbf{Datasets.} Experiments were conducted on multi-coil brain and knee MRI data from two public datasets: fastMRI \cite{zbontar2018fastmri} and SKM-TEA \cite{skmtea}. In fastMRI, training, validation, and test splits contained 7200, 1800 and 3600 cross-sections (corresponding to 240, 60 and 120 non-overlapping subjects). In SKM-TEA, the splits contained 6880, 2640 and 2880 cross-sections (86, 33 and 36 non-overlapping subjects). Undersampled acquisitions were retrospectively generated at acceleration rates $R$$=$4 and 8 using two-dimensional variable-density undersampling with a fully sampled central region of 20$\times$20. Coil sensitivities were estimated with ESPIRiT \cite{uecker2014espirit} after compressing  multi-coil data onto 5 virtual coils preserving 90\% of the variance \cite{zhang2013coil}. Zero-filled reconstructions of undersampled data were coil-combined to form complex-valued network inputs on a 384$\times$384 grid, with magnitude images taken as outputs. 
 
\textbf{Training and evaluation.} All models were trained, validated and tested on the same subject-level splits, using Nvidia RTX Pro 6000 (96\,GB) GPUs. Training was performed via Adam optimizer up to 50 epochs with a batch size of 16 and cosine learning rate decaying from 10$^{-4}$ to 10$^{-6}$. 
Key model hyperparameters including learning rate and number of epochs were selected via cross-validation. In-domain evaluations used models trained and tested on the same dataset, whereas cross-dataset evaluations used models trained on one dataset and tested on the other. Reconstructions were evaluated with peak signal-to-noise ratio (PSNR) and structural similarity index (SSIM) measured with respect to reference images derived from fully-sampled acquisitions. Significance of performance differences among methods was assessed with non-parametric Wilcoxon signed-rank tests (p$<$0.05).

\textbf{Foundation model backbones.}
Three medical foundation model (FM) backbones built for analysis tasks were adapted to MRI reconstruction: RadioDINO~\cite{radioDINO} (ViT-S/16), BiomedCLIP~\cite{biomedclip} (ViT-B/16) and MedSigLIP~\cite{medsiglip} (ViT-So400m/14). Following prior work on dense image prediction, each encoder was paired with the DPT decoder of Depth Anything~\cite{yang2024depth} to enable image output. For RadioDINO and BiomedCLIP, the real and imaginary image channels were supplemented with a constant-one channel, and positional embeddings were interpolated to the input image grid. For MedSigLIP, magnitude, real and imaginary channels were bilinearly resized to 448$\times$448. To match the input dimensionality of DPT, BiomedCLIP and MedSigLIP representations were projected to 384 channels using a 1$\times$1 convolution shared across stages.

\subsection{Implementation of LEAF-MRI}
The encoder and decoder of FM backbones remained frozen during adaptation with LEAF-MRI. Adapters were attached at $J$$=$4 decoder stages, with reconstruction states and imaging operators defined on grid sizes of 48$\times$48, 96$\times$96, 192$\times$192 and 384$\times$384. Representations from encoder blocks \{2, 5, 8, 11\} for RadioDINO and BiomedCLIP and \{6, 13, 19, 26\} for MedSigLIP were decoded by DPT and bilinearly resized to the respective grids. $\mathcal{U}_j$ performed bilinear upsampling by a factor of two. The shared correction head comprised a fusion block, a 1$\times$1 convolution with GELU activation, two residual blocks and a 1$\times$1 output convolution. $\mathcal{B}_j$ and $\mathcal{B}_{\mathrm{N}}$ were 3$\times$3 convolutions mapping 2 to 64 channels, with GELU activation for $\mathcal{B}_j$ and zero initialization for $\mathcal{B}_{\mathrm{N}}$. The damping factor was $\rho$$=$0.8, and the shared step size $\eta$ was initialized to 1 ($\lambda$$=$0.25) and learned via softplus parameterization. Eq.~\ref{eq:adapter_range_null} was approximated with four conjugate gradient iterations. Fixed points were computed via Anderson acceleration with memory 5, tolerance $\tau$$=$10$^{-3}$ and a maximum of 25 iterations.

\begin{figure*}[t]
\centering
\vspace{-0.27cm}
\includegraphics[width=0.95\textwidth]{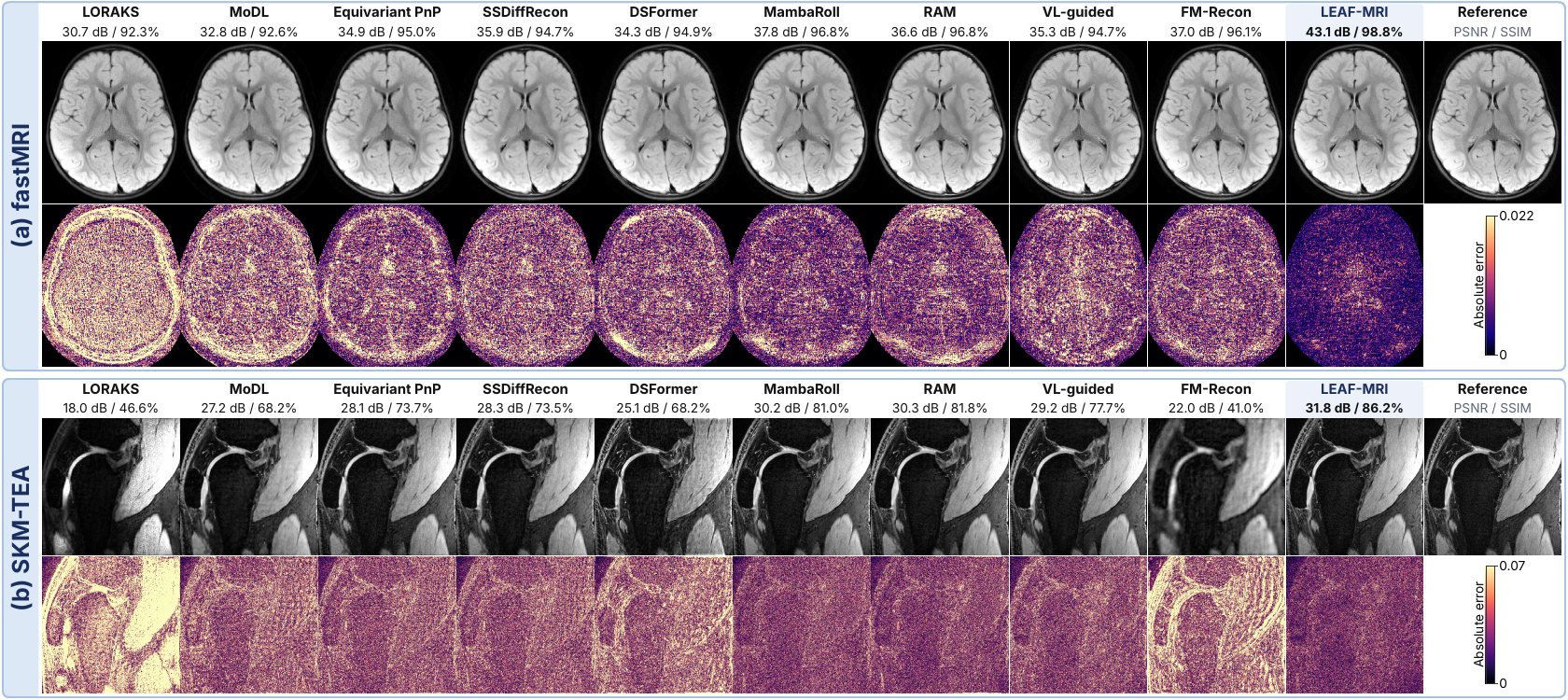}
\caption{\textbf{Reconstructions with competing methods.} Representative reconstructions at 8$\times$ acceleration in \textbf{(a)}~fastMRI and \textbf{(b)}~SKM-TEA. PSNR (dB)/SSIM (\%) of the displayed cross-section are given above each reconstruction, with absolute error maps shown below.}
\label{fig:recon-methods}
\end{figure*}

\subsection{Competing Methods}
LEAF-MRI was demonstrated against three groups of baselines: alternative FM adaptation strategies, task-specific reconstruction methods including unrolled, transformer and diffusion baselines, and recent FM-based reconstruction methods.

\textbf{FM adaptation methods.} Each FM backbone was evaluated with four alternative adaptation strategies. Full fine-tuning (FT) updated all FM parameters, whereas low-rank adaptation (LoRA) \cite{hu2022lora} updated encoder attention projections through low-rank matrices and trained the DPT decoder. Ranks of 6, 8 and 16 were used for the projections in RadioDINO, BiomedCLIP, and MedSigLIP, respectively. FT and LoRA were also implemented in an unrolled architecture interleaving the encoder--decoder mapping with hard DC over five weight-sharing cascades \cite{hashmi2026foundation} (Unrolled-FT and Unrolled-LoRA).

\textbf{Task-specific reconstruction methods.}
Several task-specific reconstruction methods were considered including LORAKS \cite{LORAKS}, MoDL \cite{MoDl}, Equivariant PnP \cite{terris2024equivariant}, SSDiffRecon \cite{korkmaz2023selfsupervised}, DSFormer \cite{zhou2023dsformer} and MambaRoll \cite{Mambaroll}. For LORAKS, the k-space neighborhood radius and matrix rank were set to 2 and 15. Equivariant PnP used a fixed DRUNet denoiser pretrained on fully-sampled training images from the respective dataset. The remaining methods employed five cascades.

\textbf{FM-based reconstruction methods.}
RAM \cite{RAM} was applied using its released weights, as preliminary fine-tuning experiments did not yield noticeable benefits. Vision-language-guided reconstruction (VL-guided) \cite{feng2026foundation} adapted a pretrained unrolled network at test time using k-space fidelity and a contrastive loss based on Janus-Pro-1B representations. FM-Recon \cite{lyu2026fmrecon} was trained using a unrolled recurrent U-Net conditioned via Cross-FiLM on features extracted by a frozen DINOv2 encoder \cite{oquab2023dinov2}.

\begin{table}[t]
\centering
\caption{ Runtime (ms) and memory use (MB) per cross-section, along with trainable and total parameter counts (M). (FM backbones are marked as $^a$: RadioDINO, $^b$: BiomedCLIP, $^c$: MedSigLIP.)}
\label{tab:computational-efficiency}
\renewcommand{\arraystretch}{1.1}
\setlength{\tabcolsep}{3pt}
\resizebox{0.95\columnwidth}{!}{%
\begin{tabular}{@{}lcccccc@{}}
\toprule
& \multicolumn{2}{c}{Runtime (ms)}
& \multicolumn{2}{c}{Memory (MB)}
& \multicolumn{2}{c}{Parameters (M)} \\
\cmidrule(lr){2-3}\cmidrule(lr){4-5}\cmidrule(lr){6-7}
& Training & Inference
& Training & Inference
& Trainable & Total \\
\midrule
LORAKS          & --    & 231.5    & --    & 399  & 0     & 0      \\
MoDL            & 25.4  & 5.5      & 451   & 215  & 0.11  & 0.11   \\
Equivariant PnP & --    & 54.1     & --    & 236  & 2.73  & 24.39  \\
SSDiffRecon     & 59.7  & 106.1    & 4977  & 707  & 0.07  & 0.07   \\
DSFormer        & 243.0 & 85.0     & 21412 & 1075 & 0.62  & 0.62   \\
MambaRoll       & 164.1 & 30.4     & 4966  & 451  & 1.29  & 1.29   \\
\midrule
RAM             &  --  & 71.6     &  --  & 778  & 35.62 & 35.62  \\
VL-guided       & --    & 168650.0 & --    & 7875 & 0.85 & 2158.29\\
FM-Recon       & 87.8  & 34.9     & 4141  & 778  & 9.52  & 95.24  \\
\midrule
Unrolled-FT\SP{a}   & 115.6 & 19.5  & 714  & 413  & 24.39  & 24.39  \\
Unrolled-FT\SP{b}   & 130.9 & 29.3  & 975  & 902  & 88.82  & 88.82  \\
Unrolled-FT\SP{c}   & 866.3 & 182.6 & 3675 & 3604 & 431.29 & 431.29 \\
Unrolled-LoRA\SP{a} & 108.5 & 18.3  & 577  & 326  & 2.89   & 24.56  \\
Unrolled-LoRA\SP{b} & 152.0 & 30.8  & 646  & 576  & 3.18   & 89.27  \\
Unrolled-LoRA\SP{c} & 838.6 & 193.6 & 2123 & 2054 & 6.71   & 435.28 \\
\midrule
LEAF-MRI\SP{a}  & 552.3 & 350.6 & 1608 & 532  & 0.16 & 24.52  \\
LEAF-MRI\SP{b} & 527.1 & 345.4 & 1864 & 788  & 0.45 & 89.24  \\
LEAF-MRI\SP{c}  & 512.4 & 316.3 & 3256 & 2089 & 1.93 & 433.19 \\
\bottomrule
\end{tabular}%
}
\end{table}

\begin{table*}[t]
\vspace{-0.15cm}
\begin{minipage}[t]{0.325\textwidth}\vspace{0pt}
\captionsetup{justification=justified,singlelinecheck=false}
\caption{\textbf{Ablation studies.} PSNR (dB) and SSIM (\%) with LEAF-MRI and its variants examining individual design elements and decoder pretraining, using RadioDINO as the FM backbone. Results are listed as mean$\pm$std across test subjects.}
\label{tab:ablation}
\end{minipage}\hfill
\begin{minipage}[t]{0.625\textwidth}\vspace{0pt}\centering
\renewcommand{\arraystretch}{1.1}
\setlength{\tabcolsep}{5pt}
\resizebox{\linewidth}{!}{%
\begin{tabular}{@{}lcccc@{}}
\toprule
\multirow{2}{*}{\textbf{Variant}} & \multicolumn{2}{c}{fastMRI} & \multicolumn{2}{c}{SKM-TEA} \\
\cmidrule(lr){2-3}\cmidrule(lr){4-5}
& $4\times$ & $8\times$ & $4\times$ & $8\times$ \\
\midrule
w/ single scale & 47.2{\scriptsize$\pm$4.2}\,/\,99.2{\scriptsize$\pm$0.8} & 40.4{\scriptsize$\pm$3.4}\,/\,97.3{\scriptsize$\pm$2.1} & 35.7{\scriptsize$\pm$1.3}\,/\,93.2{\scriptsize$\pm$0.9} & 31.3{\scriptsize$\pm$1.2}\,/\,83.2{\scriptsize$\pm$1.9} \\
w/o NS proj. & 45.9{\scriptsize$\pm$4.0}\,/\,99.0{\scriptsize$\pm$0.9} & 39.7{\scriptsize$\pm$3.3}\,/\,96.9{\scriptsize$\pm$2.3} & 34.3{\scriptsize$\pm$1.4}\,/\,90.8{\scriptsize$\pm$1.3} & 30.5{\scriptsize$\pm$1.2}\,/\,80.4{\scriptsize$\pm$2.3} \\
w/ vanilla DC & 37.8{\scriptsize$\pm$2.7}\,/\,96.1{\scriptsize$\pm$2.5} & 35.7{\scriptsize$\pm$2.6}\,/\,94.3{\scriptsize$\pm$3.5} & 30.3{\scriptsize$\pm$1.1}\,/\,80.3{\scriptsize$\pm$2.1} & 28.5{\scriptsize$\pm$1.1}\,/\,72.7{\scriptsize$\pm$2.8} \\
w/ single pass & 45.2{\scriptsize$\pm$3.8}\,/\,98.8{\scriptsize$\pm$1.1} & 39.6{\scriptsize$\pm$3.2}\,/\,96.9{\scriptsize$\pm$2.3} & 33.8{\scriptsize$\pm$1.4}\,/\,89.6{\scriptsize$\pm$1.5} & 30.6{\scriptsize$\pm$1.2}\,/\,80.6{\scriptsize$\pm$2.3} \\
w/o FM feat. & 45.3{\scriptsize$\pm$3.9}\,/\,98.9{\scriptsize$\pm$0.9} & 39.4{\scriptsize$\pm$3.2}\,/\,97.0{\scriptsize$\pm$2.1} & 34.6{\scriptsize$\pm$1.4}\,/\,91.5{\scriptsize$\pm$1.2} & 30.7{\scriptsize$\pm$1.2}\,/\,81.4{\scriptsize$\pm$2.2} \\
\midrule
w/ med. pretrain DPT & 47.7{\scriptsize$\pm$4.2}\,/\,99.3{\scriptsize$\pm$0.8} & 40.7{\scriptsize$\pm$3.4}\,/\,97.3{\scriptsize$\pm$2.2} & 36.5{\scriptsize$\pm$1.3}\,/\,94.3{\scriptsize$\pm$0.7} & 31.7{\scriptsize$\pm$1.2}\,/\,84.8{\scriptsize$\pm$1.7} \\
\midrule
\rowcolor{gray!12}
LEAF-MRI & 47.8{\scriptsize$\pm$4.3}\,/\,99.3{\scriptsize$\pm$0.7} & 40.7{\scriptsize$\pm$3.5}\,/\,97.4{\scriptsize$\pm$2.1} & 36.4{\scriptsize$\pm$1.3}\,/\,94.2{\scriptsize$\pm$0.7} & 31.6{\scriptsize$\pm$1.1}\,/\,84.5{\scriptsize$\pm$1.7} \\
\bottomrule
\end{tabular}}
\end{minipage}
\end{table*}

\section{Results}
\subsection{Adaptation of Foundation Models}
We first compared alternative strategies for adapting the same FM backbones to MRI reconstruction (Table~\ref{tab:fm-adaptation}). Both FT and LoRA improve reconstruction over zero-shot application, with further gains generally achieved through unrolled integration. LEAF-MRI outperforms all competing strategies across FM backbones, datasets and acceleration rates (p$<$0.05). Average PSNR/SSIM gains over the four competing adaptation strategies are 8.4dB / 13.4\% in-domain and 9.7dB / 17.9\% in cross-dataset experiments. Importantly, LEAF-MRI enables all three FM backbones to attain similarly high reconstruction quality, with PSNR differences remaining within 0.6dB in-domain and 0.9dB across datasets. Representative reconstructions from competing adaptation strategies (Fig.~\ref{fig:recon-backbones}) show improved delineation of gray--white matter interfaces in brain MRI and more accurate recovery of local soft-tissue contrast in knee MRI with LEAF-MRI. The error maps indicate reduced reconstruction errors along cortical structures and around the knee joint relative to both data-driven and unrolled adaptation.

\subsection{Comparison with Reconstruction Methods}
We next compared LEAF-MRI with task-specific and FM-based reconstruction methods (Table~\ref{tab:recon-comparison}). LEAF-MRI outperforms all competing methods across FM backbones, datasets and acceleration rates (p$<$0.05), except for cross-dataset reconstruction on SKM-TEA at $R=8$, where RAM yields performance comparable to the RadioDINO and MedSigLIP variants of LEAF-MRI. On average, LEAF-MRI offers PSNR/SSIM gains of 4.0dB / 5.9\% over task-specific methods and 2.9dB / 5.0\% over FM-based methods in in-domain experiments. The respective gains in cross-dataset experiments are 4.7dB / 7.7\% and 3.7dB / 6.4\%. These results demonstrate that LEAF-MRI can exploit pretrained representations to achieve high reconstruction accuracy across FM backbones while generalizing effectively to datasets unseen during adaptation. Representative reconstructions from competing baselines (Fig.~\ref{fig:recon-methods}) generally exhibit residual errors throughout brain tissue and along cortical boundaries. Among the better-performing baselines for knee MRI, MambaRoll and RAM retain errors around the knee joint and surrounding soft tissues, whereas FM-Recon exhibits structural blurring. In comparison, LEAF-MRI reduces both diffuse errors within tissues and localized errors along tissue interfaces across the two anatomies.

\subsection{Computational Efficiency}
Table~\ref{tab:computational-efficiency} lists runtime, memory usage and parameter counts for competing methods. Across FM backbones, LEAF-MRI requires only 0.45--0.64\% of the trainable parameters needed for Unrolled-FT, compared with 1.56--11.9\% for Unrolled-LoRA. LEAF-MRI confines iterative refinement to lightweight adapters with a single forward pass through the FM. For the largest backbone (MedSigLIP), LEAF-MRI also reduces training runtime relative to both unrolled adaptation strategies. Training memory usage is lower than for SSDiffRecon, DSFormer, MambaRoll and FM-Recon across FM backbones. Among FM-based reconstruction methods, LEAF-MRI requires substantially fewer trainable parameters than RAM and FM-Recon and achieves substantially faster inference with lower memory usage than VL-guided reconstruction.

\subsection{Ablation Studies}\label{sec:ablation}
We assessed the design elements of LEAF-MRI using RadioDINO (Table~\ref{tab:ablation}). Limiting refinement to one fixed-point iteration per adapter (\emph{w/ single pass}) or removing decoder representations (\emph{w/o FM feat.}) leads to average PSNR/SSIM losses of 1.8dB / 2.4\% and 1.6dB / 1.7\%, respectively. Losses are 1.5dB / 2.1\% without nullspace projection (\emph{w/o NS proj.}) and 6.1dB / 8.0\% with conventional DC alone (\emph{w/ vanilla DC}). Restricting adaptation to the finest-resolution decoder stage (\emph{w/ single scale}) incurs losses of 0.5dB / 0.6\%. These results support the individual contributions of multiscale adaptation, nullspace projection, adapter-matched DC, and equilibrium refinement.Note that additional pretraining of DPT for medical image recovery on the encoder's pretraining dataset (\emph{w/ med. pretrain DPT}) yields performance comparable to LEAF-MRI, suggesting that the proposed adaptation strategy is relatively insensitive to the decoder pretraining task.

\begin{figure}[t]
\centering\includegraphics[width=0.85\columnwidth]{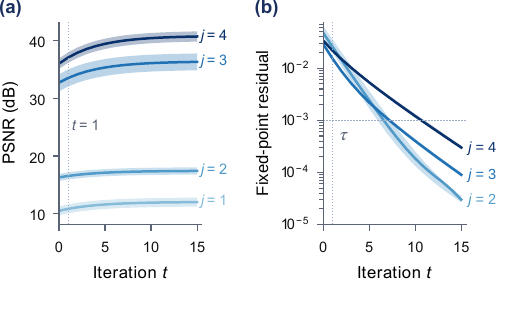}
\vspace{-0.35cm}
\caption{\textbf{(a)} PSNR of the reconstruction state and \textbf{(b)} normalized fixed-point residual as a function of iteration $t$ at adaptation point $j$ for a representative test subject. Solid lines denote mean, and shaded regions denote 95\% intervals across cross-sections. Vertical dotted lines mark the first iteration ($t=1$), and the horizontal dotted line marks the stopping tolerance ($\tau=10^{-3}$).}
\label{fig:deq}
\end{figure}

Fig.~\ref{fig:deq} shows PSNR and the normalized fixed-point residual across successive refinement iterations within each adapter for a representative test subject. Consistent with our analysis of truncated refinement, PSNR improves beyond the first iteration under a fixed decoder representation, particularly at later stages. The approximately linear decay of the residual on a logarithmic scale agrees with the geometric convergence in Eq.~\ref{eq:equilibrium_convergence}. Reconstruction quality largely stabilizes as the residual approaches the stopping tolerance $\tau=10^{-3}$.

\section{Discussion}
Adaptation of analysis-oriented foundation models for reconstruction involves both specialization of pretrained representations and their use under acquisition constraints. Conventional fine-tuning and parameter-efficient adaptation strategies address the former \cite{hu2022lora,acelora}, but do not explicitly account for acquisition physics. LEAF-MRI addresses this gap by coupling adaptation to acquisition physics at the level of individual decoder stages. The improvements over both conventional adaptation and unrolled FM integration suggest that specializing the use of pretrained representations through physics-constrained refinement can be more effective than modifying the pretrained mapping itself.

For the ViT backbones considered here, encoder blocks operate on a fixed patch grid, whereas decoder stages produce spatial representations at progressively finer resolutions. Decoder-side adaptation thus enables progressive recovery of anatomical detail while incorporating larger regions of acquired k-space through adapter-matched DC. A complementary direction would be to explore encoder-side adaptation which may help improve the extraction of anatomical representations in the presence of pronounced undersampling artifacts, particularly at high acceleration rates.

The cross-dataset performance of LEAF-MRI motivates further investigation of how local equilibrium adapters can be transferred across anatomies and acquisition protocols. Prior studies have demonstrated the benefits of transfer learning with limited reconstruction data \cite{knoll2019transfer,dar2020transfer} and test-time adaptation to individual acquisitions \cite{gungor2022adaptive}. Extensions in these directions could involve few-shot transfer of adapters trained on a source dataset or self-supervised adaptation of their parameters at test time \cite{yaman2020}. The number and placement of adapters could also be optimized according to the degree of domain shift and the availability of target-domain training data.

The small number of trainable parameters in LEAF-MRI also offers an advantage for decentralized schemes, where model parameters are exchanged without sharing imaging data \cite{elmas2022federated}. A common pretrained FM could be deployed across sites, with communication during federated training restricted to adapter parameters. Personalized federated learning enabled thorough these adapters \cite{dalmaz2024one,FedGAT} could then enable site-specific adaptation to differences in imaging data and acquisition protocols. Extensions to dynamic and quantitative MRI \cite{Zhao2015} could be pursued by defining the reconstruction state and adapter-matched DC according to the respective imaging operators. Given the broader applicability of physics-driven reconstruction across modalities \cite{Mambaroll}, local equilibrium adaptation could also be explored for CT and PET reconstruction.

\section{Conclusion}
In this study, we introduced LEAF-MRI for parameter-efficient adaptation of foundation models to MRI reconstruction through local equilibria constrained by acquisition physics. Across examined foundation model backbones, LEAF-MRI improved reconstruction relative to data-driven adaptation, unrolled integration and competing reconstruction methods on brain and knee MRI. These findings support the use of foundational representations broadly pretrained on multi-modal medical images directly in image reconstruction tasks through physics-constrained adaptation.

\bibliographystyle{IEEEtran}
\bibliography{Papers}

\end{document}